%% file: main.tex
\documentclass[aps,prb,10pt,floatfix,twocolumn,superscriptaddress,nofootinbib,longbibliography]{revtex4-2}

\usepackage{xcolor}
\usepackage{amsmath}
\usepackage{amssymb}
\usepackage{bm}
\usepackage{mathtools}
\usepackage{booktabs}
\usepackage{graphicx}
\usepackage{microtype}
\usepackage[T1]{fontenc}
\usepackage[colorlinks=true,linkcolor=blue,citecolor=blue,urlcolor=blue]{hyperref}

\newcommand{\ii}{\mathrm{i}}
\newcommand{\dd}{\mathrm{d}}
\newcommand{\Tr}{\operatorname{Tr}}
\newcommand{\Vol}{\operatorname{Vol}}
\newcommand{\BZ}{\mathrm{BZ}}

\newcommand{\Ztwo}{\mathbb Z_2}
\newcommand{\VQ}{\mathcal V_Q}

\newcommand{\zb}{\color {black}}

\begin{document}

\title{Quantum Geometric Bound in 3D Class-AII Topological Insulators}

\author{Wenyun Wu}
\affiliation{Guangdong Provincial Key Laboratory of Magnetoelectric Physics and Devices,
State Key Laboratory of Optoelectronic Materials and Technologies, School of Physics, Sun Yat-Sen University, Guangzhou 510275, China}

\author{Zhongbo Yan}
\email{yanzhb5@mail.sysu.edu.cn}
\affiliation{Guangdong Provincial Key Laboratory of Magnetoelectric Physics and Devices,
State Key Laboratory of Optoelectronic Materials and Technologies, School of Physics, Sun Yat-Sen University, Guangzhou 510275, China}
\date{\today}

\begin{abstract}
In two dimensions, both the Chern number and the
$\mathbb{Z}_2$ invariant of time-reversal-invariant
insulators impose lower bounds on the integrated
quantum metric.
In higher dimensions, approaches based on K\"ahler
geometry and calibrated geometry have established
quantum volume bounds for a wide range of topological
phases.
However, these approaches cannot be directly applied
to the strong $\mathbb{Z}_2$ topology of
three-dimensional time-reversal-invariant insulators.
Here we establish a lower bound on the quantum volume
of three-dimensional class-AII insulators with two
valence and two conduction bands,
$\mathcal{V}_Q\geq(\pi^2/\sqrt{2})\,\nu_0$,
where $\nu_0\in\{0,1\}$ denotes the strong
$\mathbb{Z}_2$ topological invariant.
We demonstrate that the bound can be saturated
and further extend it to a class of axion insulators.
\end{abstract}

\maketitle

\section{Introduction}
\label{sec:introduction}

Topological phases of matter are distinguished by obstructions to continuously
deforming one gapped state into another without closing the bulk energy gap
or violating the symmetries that define the phase. In noninteracting band
systems, such obstructions are encoded in the momentum dependence of the
occupied Bloch subspace over the Brillouin zone. Stable free-fermion
topological phases are organized by the tenfold-way classification according
to their Altland--Zirnbauer symmetry classes
\cite{Schnyder2008,Kitaev2009,Ryu2010}. Spatial symmetries further enrich
this classification and give rise to crystalline topological phases
\cite{RevModPhys.88.035005}.

Nontrivial band topology has a direct geometric consequence: the occupied
Bloch subspace cannot be made momentum independent without leaving the
topological phase and must therefore retain nontrivial variation across the
Brillouin zone.
Quantum geometry characterizes this variation and is encoded in the quantum
geometric tensor.  Its real part defines the quantum metric, while its
imaginary part gives the Berry curvature
\cite{ProvostVallee1980}.
The Brillouin-zone integral of the quantum metric determines the
gauge-invariant Wannier spread and the localization tensor
\cite{MarzariVanderbilt1997,SouzaWilkensMartin2000,Resta2011}.  The quantum
metric also controls the geometric contribution to the superfluid weight of
flat-band and multiband superconductors
\cite{PeottaTorma2015,Julku2016,Liang2017} and contributes to optical, dielectric, capacitive,
and orbital magnetic responses
\cite{SouzaWilkensMartin2000,Gao2015,Komissarov2024}. 

Related geometric effects also arise in correlated Chern-band and excitonic
phases, as well as in geometry-controlled boundary localization
\cite{Haldane2011,Roy2014,JacksonMollerRoy2015,LeeClaassenThomale2017,
HuHyartPikulinRossi2022,VermaGuerciQueiroz2024,GuoMaYingLaw2025,
MaHuLaw2025,ChauXiangChenLaw2026}.
They further enter nonlinear and resonant optical responses and electron--phonon
coupling, and are becoming directly accessible in solid-state experiments
\cite{GaoYangNiu2014,SodemannFu2015,AhnGuoNagaosaVishwanath2022,
YuCiccarinoBiancoEtAl2024,KimChungQianEtAl2025,SalaLongoMercaldoEtAl2026}.

Given the broad physical implications of quantum geometry,
a fundamental question is whether band topology imposes
a quantitative lower bound on the variation of Bloch states
across the Brillouin zone.
In one dimension, the quantum distance accumulated along
the Brillouin zone is bounded from below by the absolute
value of the Berry phase, taken in the principal branch
\cite{PaiZhang2026}.
In two dimensions, the positivity of the quantum geometric
tensor leads to a lower bound on the integrated quantum
metric in terms of the Chern number.
The geometric origin of this bound and its saturation
can be understood within the framework of K\"ahler
geometry~\cite{MeraOzawa2021Kahler}.
For a pair of real Bloch bands, an analogous bound
has been established in terms of the Euler class
\cite{PhysRevLett.124.167002,KwonYang2024}.
More recently, Yu \textit{et al.} established a
general bound in terms of the absolute Wilson-loop
winding, which recovers both the Chern and Euler
bounds and further yields a lower bound associated
with the time-reversal-protected $\Ztwo$ invariant
\cite{Yu2025}.

The two-dimensional {\zb (2D)} Chern and Euler bounds can both
be expressed in terms of the quantum volume
\cite{MeraOzawa2021Kahler,KwonYang2024}.
In $d$ spatial dimensions, the quantum volume is
defined as
\begin{equation}
    \VQ = \int_{\BZ} \dd^d k\,
    \sqrt{\det g(\bm{k})},
    \label{eq:volume-intro}
\end{equation}
where $g(\bm{k})$ is the quantum metric of the
occupied bands.
Mera, Zhang, and Goldman showed that for Dirac
Hamiltonians, the quantum volume is bounded from
below by Chern numbers in even dimensions and
winding numbers in odd dimensions
\cite{MeraZhangGoldman2022}.
In particular, for three-dimensional {\zb (3D)} chiral Dirac
Hamiltonians, they established
\begin{equation}
    \VQ \geq \frac{\pi^2}{\sqrt{2}}\,|\nu_3|,
    \label{eq:dirac-volume-bound}
\end{equation}
where $\nu_3$ denotes the 3D winding number.

Recent progress has extended these results beyond
Dirac Hamiltonians.
In four dimensions, a lower bound on the quantum volume
in terms of the second Chern number has been established
and understood from the perspective of quaternion-K\"ahler
geometry~\cite{LimJungQianYang2026,Zhao2026Second,
Hwang2026Quaternionic}.
In 3D, the winding-number bound in
Eq.~\eqref{eq:dirac-volume-bound} has been extended
beyond Dirac Hamiltonians to class-AIII insulators
using calibrated geometry
\cite{Palumbo2026Calibrated,LimJungYang2026}.
These developments have revealed that a broad family
of quantum volume bounds associated with integer-valued
topological invariants can be understood within a
unified framework of calibrated geometry
\cite{Palumbo2026Calibrated,LimJungYang2026}.

The derivation of the above quantum volume bounds
in three and four dimensions relies on a local
inequality between the quantum volume element and
a gauge-invariant density whose integral yields
an integer-valued topological invariant.
For {\zb 3D} class-AII insulators, however,
the strong $\Ztwo$ invariant is related to the
Chern--Simons integral of the occupied bands
\cite{EssinMooreVanderbilt2009,WangQiZhang2010CS}.
Although the Chern--Simons integral is gauge invariant
modulo integers, its local density depends on the {\zb gauge}
choice of the occupied Bloch states.
This gauge dependence complicates a direct comparison
with the quantum volume element.
It therefore remains unclear whether a nontrivial
strong $\Ztwo$ invariant imposes a nonzero lower
bound on the quantum volume.

In this work, we establish a lower bound on the quantum
volume of 3D class-AII insulators with
two valence and two conduction bands,
\begin{equation}
    \VQ \geq \frac{\pi^2}{\sqrt{2}}\,\nu_0 ,
    \label{eq:aii-volume-bound-intro}
\end{equation}
where $\nu_0\in\{0,1\}$ denotes the strong $\Ztwo$
topological invariant.
We show that this bound can be saturated.
For $\nu_0=1$, the minimum quantum volume coincides
with that of a {\zb 3D} class-AIII insulator
with unit winding number.

To overcome the gauge dependence of the local
Chern--Simons density, {\zb our key method is to} introduce a family of local
densities parametrized by a reference state,  whose
integrals reproduce the Chern--Simons integral modulo
integers.
By averaging the absolute values of these densities
over all reference states, we establish a local
inequality that leads to the quantum volume bound
in Eq.~\eqref{eq:aii-volume-bound-intro}.
We further extend this bound to a broader class
of axion insulators {\zb in which time-reversal symmetry 
is broken.}

The remainder of this paper is organized as follows.
In Sec.~\ref{sec:bound}, we present the main steps
of the proof, with detailed derivations provided in
the Supplemental Material~\cite{SM}.
In Sec.~\ref{sec:models}, we find an explicit model
that saturates the bound.
In Sec.~\ref{sec:axion}, we extend the bound
to a class of axion insulators with broken
time-reversal symmetry.
Sections~\ref{sec:discussion} and~\ref{sec:summary}
are devoted to the discussion and summary, respectively.

\section{Quantum volume bound for 3D
strong topological insulators}
\label{sec:bound}

\subsection{Quantum geometry and the topological bound}

We consider a {\zb 3D} four-band Bloch
Hamiltonian $H(\bm{k})$ with two valence bands and
two conduction bands separated by a finite energy gap.
The Hamiltonian is smooth and periodic in momentum
space and satisfies time-reversal symmetry,
\begin{equation}
    \Theta H(\bm{k})\Theta^{-1}=H(-\bm{k}),
    \qquad \Theta^2=-1,
    \label{eq:T-main}
\end{equation}
where $\Theta$ is a momentum-independent antiunitary
operator.

Let $\{|v_n(\bm{k})\rangle\}_{n=1,2}$ and
$\{|c_n(\bm{k})\rangle\}_{n=1,2}$ form orthonormal
bases of the valence and conduction subspaces,
respectively. The corresponding projection operators
are
\begin{equation}
    P=\sum_{n=1}^2|v_n\rangle\langle v_n|,
    \qquad Q=1-P,
    \label{eq:projectors-main}
\end{equation}
where the momentum dependence is suppressed for
brevity. Throughout this work, momentum derivatives
are taken in a fixed periodic orbital basis.

The quantum geometric tensor of the valence
subspace is given by
\begin{equation}
    \mathcal G_{ij}
    =\Tr[P(\partial_iP)(\partial_jP)]
    =g_{ij}+\frac{\ii}{2}\Omega_{ij},
    \label{eq:qgt-main}
\end{equation}
where $\partial_i=\partial/\partial k_i$, with
$i,j=x,y,z$. The real and imaginary parts determine
the quantum metric $g_{ij}$ and the Abelian Berry
curvature $\Omega_{ij}$, respectively.
Since $\partial_iQ=-\partial_iP$, the two band
subspaces share the same quantum metric,
\begin{equation}
    g_{ij}
    =\frac12\Tr(\partial_iP\,\partial_jP)
    =\frac12\Tr(\partial_iQ\,\partial_jQ).
    \label{eq:metric-main}
\end{equation}
The corresponding quantum volume is
\begin{equation}
    \VQ=\int_{\BZ}\sqrt{\det g(\bm{k})}\,\dd^3k,
    \label{eq:volume-main}
\end{equation}
where the integration extends over the entire
Brillouin zone (BZ).

Geometrically, $\sqrt{\det g}$ measures the
{\zb 3D} volume spanned by the variations
of the valence subspace along the three momentum
directions. The local volume element vanishes whenever
the three projector derivatives are linearly
dependent. In particular, a stack of
decoupled {\zb 2D} insulators has vanishing
{\zb 3D} quantum volume even when each
layer is topologically nontrivial, {\zb since the projector derivative along 
the stacking direction vanishes identically}.

Our main result is a lower bound on the quantum
volume of {\zb 3D} four-band insulators
in class AII,
\begin{equation}
    \VQ\geq\frac{\pi^2}{\sqrt{2}}\,\nu_0,
    \label{eq:main}
\end{equation}
where $\nu_0\in\{0,1\}$ denotes the strong
$\Ztwo$ topological invariant.
Thus, a nontrivial strong $\Ztwo$ index enforces
a minimum quantum volume of $\pi^2/\sqrt{2}$.
This bound is saturated by a four-band lattice
Hamiltonian with finite-range hopping, as
demonstrated in Sec.~\ref{sec:models}.

\subsection{Reference-state representation of the
Chern--Simons invariant}

In {\zb 2D} Chern insulators, the local
inequality $\sqrt{\det g}\geq|\Omega_{xy}|/2$
provides a direct connection between the quantum
metric and the Chern number. Extending this argument
to {\zb 3D} strong topological insulators
presents a difficulty associated with the gauge
dependence of the Chern--Simons density.

To see this, consider the non-Abelian Berry
connection and curvature of the valence bands,
\begin{equation}
    A^v=-\ii U_v^\dagger\dd U_v,
    \qquad
    F^v=\dd A^v+\ii A^v\wedge A^v,
    \label{eq:berry-main}
\end{equation}
where $U_v=(|v_1\rangle,|v_2\rangle)$ is a smooth
periodic Bloch frame, and {\zb $\dd$ and $\wedge$ denote 
 the exterior derivative and the wedge product, respectively.}  The corresponding quantities
$A^c$ and $F^c$ are defined analogously.
Time-reversal symmetry implies that the Abelian
Berry curvature
$\Omega_{ij}=\Tr F_{ij}^v=-\Tr F_{ij}^c$
is odd under momentum reversal. Consequently,
all first Chern numbers vanish, and both band
subspaces admit globally smooth periodic Bloch
frames.

The strong $\Ztwo$ invariant is related to the
Chern--Simons integral of the valence bands
\cite{EssinMooreVanderbilt2009,WangQiZhang2010CS}
through
\begin{align}
    P_3
    &=\frac{1}{8\pi^2}
    \int_{\BZ}\Tr\left(
    A^v\wedge F^v
    -\frac{\ii}{3}A^v\wedge A^v\wedge A^v
    \right)
    \nonumber\\
    &\equiv\frac{\nu_0}{2}\pmod{1}.
    \label{eq:cs-main}
\end{align}
Although the Chern--Simons integral is gauge
invariant modulo integers, its local density
depends on the choice of the Bloch frame.
This gauge dependence makes it difficult to
establish a direct inequality relating the
absolute value of the Chern--Simons density
to the quantum volume element $\sqrt{\det g}$.

To overcome this difficulty, we construct two
local densities associated with the valence and
conduction subspaces, respectively, both
parametrized by a momentum-independent reference
state $|a\rangle$.
{\zb The integrals of these local densities} over the BZ agree with $P_3$ modulo
integers.
In Sec.~\ref{sec:averaging}, we show that
averaging the absolute values of these densities
over the reference states yields a local upper
bound in terms of the quantum volume element
$\sqrt{\det g}$.

Let us first clarify the details of constructing the local densities. Consider a normalized reference state
$|a\rangle\in\mathbb C^4$ and its projections
onto the valence and conduction subspaces,
\begin{equation}
    |v_1\rangle
    =\frac{P|a\rangle}{\sqrt{\langle a|P|a\rangle}},
    \qquad
    |c_1\rangle
    =\frac{Q|a\rangle}{\sqrt{\langle a|Q|a\rangle}}.
    \label{eq:projected-main}
\end{equation}
The normalized reference states, including their
overall $U(1)$ phases, form the unit sphere $S^7$
in $\mathbb C^4$. {\zb The two expressions in Eq.~(\ref{eq:projected-main}) imply that not every state can serve as a reference state. 
Evidently, states
satisfying  either $P|a\rangle=0$ or $Q|a\rangle=0$
must be excluded. However, the set of such states has 
measure zero in the space of all states. To see this, note that at a fixed momentum, 
the condition $P|a\rangle=0$
restricts $|a\rangle$ to the unit sphere $S^3$
in the {\zb 2D} complex conduction subspace.
As $\bm{k}$ varies over the {\zb 3D} BZ,
the union of these exceptional sets has dimension
at most six and hence has measure zero in $S^7$.
The same argument applies to states satisfying $Q|a\rangle=0$.
Therefore, in practice we can safely ignore these zero-measure 
states when averaging over the reference states.}

Since the first Chern numbers vanish, these
states can be completed to smooth periodic frames
$U_v=(|v_1\rangle,|v_2\rangle)$ and
$U_c=(|c_1\rangle,|c_2\rangle)$.
For a given $|a\rangle$, the remaining gauge
freedom consists of the independent phase choices
of $|v_2\rangle$ and $|c_2\rangle$.

We first consider the valence subspace and
suppress the superscript $v$ on the Berry
connection and curvature.
Here $A_{mn}$ and $F_{mn}$ denote the matrix
elements of $A^v$ and $F^v$, respectively,
in the ordered Bloch frame
$U_v=(|v_1\rangle,|v_2\rangle)$, with $m,n=1,2$.
To eliminate the dependence on the phase of
$|v_2\rangle$, we introduce the Abelian
Chern--Simons integral
\begin{equation}
    I=\frac{1}{8\pi^2}
    \int_{\BZ}\Tr A\wedge\Tr F.
    \label{eq:iab-main}
\end{equation}
Time-reversal symmetry ensures that $I=0$ in
any smooth periodic Bloch frame, even when the
Abelian Berry curvature is locally nonzero.
The proof is given in
Appendix~D of the
Supplemental Material.

Subtracting Eq.~\eqref{eq:iab-main} from the
Chern--Simons integral and integrating by parts
over the BZ eliminates the connection element
$A_{22}=-\ii\langle v_2|\dd v_2\rangle$.
The resulting expression reads
\begin{equation}
    \int_{\BZ}p_3^v(\bm{k};a)\,\dd^3k
    \equiv P_3-I\pmod{1},
    \label{eq:cs-reference-main}
\end{equation}
where
\begin{align}
    8\pi^2p_3^v(\bm{k};a)\,\dd^3k
    ={}&A_{12}\wedge F_{21}
    +A_{21}\wedge F_{12}
    \nonumber\\
    &-2A_{11}\wedge F_{22}
    \nonumber\\
    &-2\ii A_{11}\wedge A_{12}\wedge A_{21}.
    \label{eq:density-main}
\end{align}
Here the subscripts $1,2$ label the two basis
states of the valence subspace.
Under $|v_2\rangle\rightarrow
e^{\ii\chi(\bm{k})}|v_2\rangle$, the phase
factors cancel separately in each term of
Eq.~\eqref{eq:density-main}.
The local density $p_3^v$ is therefore uniquely
determined by the projected reference state and
the valence subspace.

Applying the same construction to the conduction
subspace yields a second local density $p_3^c$.
The two subspaces share the same strong $\Ztwo$
index because their direct sum is topologically
trivial. Since the Abelian Chern--Simons integrals
vanish in both subspaces, we obtain
\begin{align}
    \int_{\BZ}p_3^v(\bm{k};a)\,\dd^3k
    &\equiv
    \int_{\BZ}p_3^c(\bm{k};a)\,\dd^3k
    \nonumber\\
    &\equiv P_3
    \equiv\frac{\nu_0}{2}\pmod{1}.
    \label{eq:congruence-main}
\end{align}
This relation holds for almost every fixed
reference state $|a\rangle$.
In particular, for $\nu_0=1$, the absolute
value of each integral is bounded from below
by $1/2$, independently of the choice of
$|a\rangle$.

\subsection{Reference-state averaging and the quantum volume}
\label{sec:averaging}

To establish the connection between the local densities
$p_3^v$ and $p_3^c$ and the quantum volume, we first
express the quantum geometric tensor in terms of the
interband matrix elements of the projector derivatives.

At a given momentum $\bm{k}$, we choose orthonormal
bases $\{|e_1^v\rangle,|e_2^v\rangle\}$ and
$\{|e_1^c\rangle,|e_2^c\rangle\}$ of the valence and
conduction subspaces, respectively, independent of
the reference state $|a\rangle$.
In these bases, we define the $2\times 2$ matrices
\begin{equation}
    (X_i)_{mn}
    =\langle e_m^c|\partial_iP|e_n^v\rangle,
    \qquad m,n=1,2.
    \label{eq:interband-main}
\end{equation}
Since $P(\partial_iP)P=Q(\partial_iP)Q=0$,
the quantum geometric tensor takes the form
\begin{equation}
    \mathcal{G}_{ij}
    =\Tr(X_i^\dagger X_j)
    =g_{ij}+\frac{\ii}{2}\Omega_{ij}.
    \label{eq:interband-qgt-main}
\end{equation}

We next express the Berry connection entering
Eq.~\eqref{eq:density-main} in terms of the same
interband matrices.
Using Eq.~\eqref{eq:projected-main}, we decompose
the reference state as
\begin{equation}
    |a\rangle
    =\cos\theta\,|v_1\rangle
    +\sin\theta\,|c_1\rangle,
    \label{eq:reference-angle-main}
\end{equation}
where $\cos\theta=\sqrt{\langle a|P|a\rangle}$
and $\sin\theta=\sqrt{\langle a|Q|a\rangle}$,
with {\zb $0<\theta<\pi/2$}.

Differentiating $P|a\rangle=\cos\theta\,|v_1\rangle$
with respect to momentum at fixed $|a\rangle$ gives
\begin{equation}
    (\partial_iP)|a\rangle
    =(\partial_i\cos\theta)|v_1\rangle
    +\cos\theta\,|\partial_i v_1\rangle.
    \label{eq:reference-derivative-main}
\end{equation}
Taking the inner products with $|v_1\rangle$ and
$|v_2\rangle$ and using $P(\partial_iP)P=0$, we obtain
\begin{align}
    (A_i^v)_{11}
    &=\tan\theta\,
    \operatorname{Im}
    \langle v_1|X_i^\dagger|c_1\rangle,
    \label{eq:connection-diagonal-main}\\
    (A_i^v)_{21}
    &=-\ii\tan\theta\,
    \langle v_2|X_i^\dagger|c_1\rangle.
    \label{eq:connection-interband-main}
\end{align}
Here, the valence and conduction states appearing
in the matrix elements of $X_i^\dagger$ are represented
in the fixed bases introduced in
Eq.~\eqref{eq:interband-main}.
The corresponding expressions for the conduction
subspace follow by interchanging $P$ and $Q$.

At fixed momentum, the matrices $X_i$ remain unchanged
as the reference state $|a\rangle$ varies.
For $|a\rangle$ uniformly distributed on $S^7$,
the projected states $|v_1\rangle$ and $|c_1\rangle$
are independently and uniformly distributed on the
unit spheres $S^3$ of their respective subspaces.
The normalized measure on $S^7$ factorizes as
\begin{equation}
    \dd\mu(a)
    =12\cos^3\theta\sin^3\theta\,\dd\theta\,
    \dd\mu(v_1)\,\dd\mu(c_1),
    \label{eq:measure-main}
\end{equation}
where $\dd\mu(v_1)$ and $\dd\mu(c_1)$ denote the
normalized uniform measures on the two unit spheres.

We first average over the relative weights of the
reference state in the valence and conduction subspaces.
The remaining averages over the two unit spheres can
be bounded in terms of the interband matrices $X_i$.
By exploiting the relation between these matrices
and the quantum geometric tensor in
Eq.~\eqref{eq:interband-qgt-main}, we obtain the
following pointwise bound in terms of the quantum
volume element,
\begin{equation}
    \frac{1}{2}\mathbb{E}_a
    \left[
        |p_3^v(\bm{k};a)|
        +|p_3^c(\bm{k};a)|
    \right]
    \leq
    \frac{\sqrt{\det g}}{\sqrt{2}\pi^2}.
    \label{eq:local-main}
\end{equation}
{\zb Here, $\mathbb{E}_a$ denotes averaging over $|a\rangle$}. For $\det g>0$, equality in
Eq.~\eqref{eq:local-main} requires the Abelian
Berry curvature to vanish, i.e.,
$\Omega_{ij}=0$ for all $i,j$.
The detailed derivation of the inequality and
the necessary condition for saturation is presented
in Appendices~B and C of the Supplemental Material.

When $\det g=0$, the three projector derivatives
are linearly dependent, and both local densities
vanish by antisymmetry.
Equation~\eqref{eq:local-main} therefore holds
throughout the BZ.

Finally, combining Eq.~\eqref{eq:congruence-main}
with the triangle inequality and
Eq.~\eqref{eq:local-main}, we find
\begin{align}
    \frac{\nu_0}{2}
    &\leq
    \frac{1}{2}\mathbb{E}_a
    \left[
        \left|\int_{\BZ}p_3^v\,\dd^3k\right|
        +\left|\int_{\BZ}p_3^c\,\dd^3k\right|
    \right]
    \nonumber\\
    &\leq
    \frac{1}{2}\int_{\BZ}
    \mathbb{E}_a
    \left[
        |p_3^v|+|p_3^c|
    \right]\dd^3k
    \nonumber\\
    &\leq
    \frac{1}{\sqrt{2}\pi^2}
    \int_{\BZ}\sqrt{\det g}\,\dd^3k
    \nonumber\\
    &=\frac{\VQ}{\sqrt{2}\pi^2}.
    \label{eq:chain-main}
\end{align}
This establishes the quantum volume bound in
Eq.~\eqref{eq:main}.

\section{Saturation of the quantum volume bound}
\label{sec:models}

\subsection{Strong topological insulators with minimal quantum volume}

\begin{figure*}[t]
    \centering
    \includegraphics[width=\textwidth]{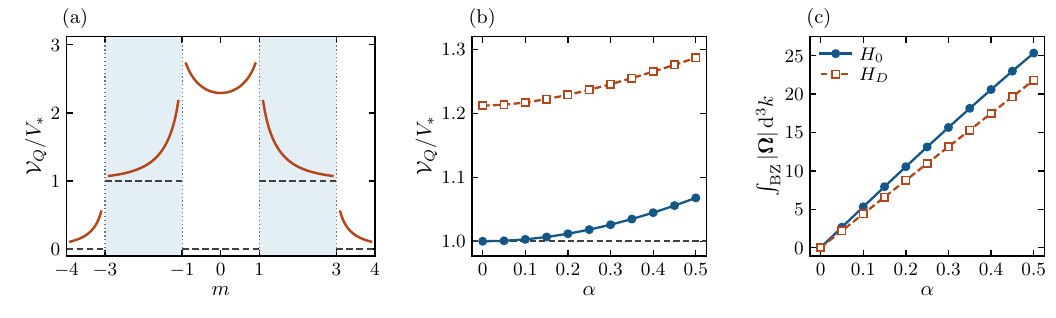}
    \caption{(a) Quantum volume of $H_D$ as a function of
    $m$. Shading indicates the strong topological phases,
    and vertical dotted lines mark bulk gap closings.
    (b) Quantum volume and (c)
    $\int_{\BZ}|\bm{\Omega}|\,\dd^3k$ as functions of
    the perturbation strength $\alpha$, where
    $\bm{\Omega}=(\Omega_{yz},\Omega_{zx},\Omega_{xy})$.
    Circles denote $H_0$ and squares denote $H_D$ at $m=2$.
    Horizontal dashed lines in (a) and (b) indicate the
    lower bound on $\VQ/V_*$, with $V_*=\pi^2/\sqrt{2}$.
    We use uniform midpoint grids of $160^3$ points in
    (a) and $80^3$ points in (b) and (c).}
    \label{fig:volume}
\end{figure*}

We first examine the bound in Eq.~\eqref{eq:main} for
four-band lattice Dirac Hamiltonians of the form
\begin{equation}
    H(\bm{k})=\sum_{i=x,y,z}d_i(\bm{k})\Gamma_i
    +d_4(\bm{k})\Gamma_4,
    \label{eq:dirac-general}
\end{equation}
where $\Gamma_i=\tau_x\sigma_i$ and $\Gamma_4=\tau_z$.
The Pauli matrices $\tau_i$ and $\sigma_i$ act on the
orbital and spin degrees of freedom, respectively.

Together with $\Gamma_5=\tau_y$, these matrices form a
set of five mutually anticommuting $4\times4$ Clifford
generators. The normalized five-component Dirac vector
lies on $S^4$. In Eq.~\eqref{eq:dirac-general}, the
coefficient of $\Gamma_5$ vanishes, confining
$\hat{\bm d}=\bm d/|\bm d|$ to the equatorial $S^3$.
The quantum metric then takes the form
\begin{equation}
    g_{ij}=\frac{1}{2}
    \partial_i\hat{\bm d}\cdot\partial_j\hat{\bm d}.
    \label{eq:dirac-metric}
\end{equation}
Thus $\VQ$ equals the volume swept out by $\hat{\bm d}$
on $S^3$, counted with multiplicity and divided by
$2\sqrt{2}$~\cite{MeraZhangGoldman2022}.

We begin with the conventional lattice Dirac model
$H_D$ on a simple cubic lattice,
\begin{equation}
    d_i=\sin k_i,\qquad
    d_4=m-\sum_{i=x,y,z}\cos k_i.
    \label{eq:dirac-main}
\end{equation}
The model preserves time reversal $\Theta=\ii\sigma_y K$
and inversion $\mathcal I=\tau_z$, where $K$ denotes
complex conjugation. The strong topological phases occur
for $-3<m<-1$ and $1<m<3$.

As shown in Fig.~\ref{fig:volume}(a), the quantum volume
exceeds the lower bound $V_*=\pi^2/\sqrt{2}$ at all
sampled masses in the two strong topological phases.
The normalized Dirac vector covers parts of $S^3$ with
opposite orientations. These contributions cancel in
the winding number but add in the quantum volume.

A single covering of $S^3$ would give
$\VQ=\Vol(S^3)/(2\sqrt{2})=V_*$.
To examine whether a lattice model can attain this value,
we consider a second Hamiltonian $H_0$ of the form
in Eq.~\eqref{eq:dirac-general}, with
\begin{align}
    d_i&=\frac{1}{4}\sin k_i
    \prod_{j\ne i}(1+\cos k_j),\nonumber\\
    d_4&=\frac{1}{4}
    \prod_{i=x,y,z}(1+\cos k_i)-1.
    \label{eq:sat-main}
\end{align}
The momentum dependence of these hopping terms is
derived from the lattice discretizations of
Ref.~\cite{DurrKoutsou2011}.
The mass $d_4$ is positive at $\Gamma$ and negative
at the other seven time-reversal-invariant momenta,
giving $\nu_0=1$ by the parity criterion
\cite{FuKane2007}.

As shown in Appendix~D\,3 of the
Supplemental Material, the normalized Dirac vector
$\hat{\bm d}$ covers the unit three-sphere $S^3$
exactly once. Consequently, the quantum volume is
\begin{equation}
    \VQ
    =\frac{\Vol(S^3)}{2\sqrt{2}}
    =\frac{\pi^2}{\sqrt{2}}
    =V_*,
    \label{eq:Vstar}
\end{equation}
demonstrating the saturation of the bound.
Numerical integration on both $80^3$ and $112^3$
momentum grids yields $\VQ\simeq 6.97886420$,
in agreement with the analytical result to eight
decimal places.

\subsection{Influence of Abelian Berry curvature on saturation}

Equality in Eq.~\eqref{eq:local-main} requires
$\Omega_{ij}=\Tr F_{ij}^v=0$ wherever
$\det g>0$. In both $H_D$ and $H_0$, time reversal and
inversion together enforce this condition throughout
the BZ. Yet at $m=2$, $H_D$ has $\VQ\simeq 8.459$,
whereas $H_0$ saturates the bound exactly.
Thus even a vanishing Abelian Berry curvature throughout
the BZ does not guarantee saturation.

To allow a finite Abelian Berry curvature while preserving
time reversal, we add the same on-site perturbation to
both models,
\begin{equation}
    \delta H=\alpha\,\tau_y\sigma_z.
    \label{eq:broken-main}
\end{equation}
This term breaks inversion and the chiral symmetry
generated by $\tau_y$. We fix $m=2$ for $H_D$.
Both models remain gapped and retain $\nu_0=1$
throughout the range $0\leq\alpha\leq0.5$.

Figures~\ref{fig:volume}(b) and~\ref{fig:volume}(c) show
that both $\VQ$ and $\int_{\BZ}|\bm{\Omega}|\,\dd^3k$
increase with $\alpha$ in the two models. The nonzero
Abelian Berry curvature signals that the valence
projector has left the $S^3$ defined by the four Dirac
matrices in Eq.~\eqref{eq:dirac-general}. In particular,
as $\alpha$ increases from $0$ to $0.5$, the quantum
volume of $H_0$ rises from $6.979$ to $7.452$, moving
away from saturation while the topological lower bound
remains unchanged.

\section{Extension to a class of axion insulators}
\label{sec:axion}

The Hamiltonian $H_0$ introduced in
Eq.~\eqref{eq:sat-main} possesses a number of
crystalline symmetries in addition to time-reversal
symmetry.
Interestingly, several of these symmetries also
protect the quantization of the Chern--Simons axion
angle $\theta_{\mathrm{CS}}=2\pi P_3$
\cite{Turner2012,Varjas2015Glide,
VarnavaSouzaVanderbilt2020,AhnYang2019C2T},
as summarized in Table~\ref{tab:point}.
This observation motivates us to examine whether
the quantum volume bound extends beyond
time-reversal-invariant topological insulators.

\begin{table}[tb]
    \caption{Symmetries of $H_0$ that quantize the
    Chern--Simons axion angle.
    Unitary and antiunitary symmetries with the
    same action on momentum are grouped together.
    The fourfold and threefold rotation axes are
    chosen along the $[001]$ and $[111]$ directions,
    respectively.
    Here $S_n$ denotes an $n$-fold rotation followed
    by reflection across the plane perpendicular
    to the rotation axis.}
    \label{tab:point}
    \centering
    \begin{tabular}{ccc}
        \toprule
        Unitary & Antiunitary & Momentum transformation \\
        \midrule
        $\mathcal I$
        & $\Theta$
        & $(-k_x,-k_y,-k_z)$ \\[3pt]
        $M_z$
        & $C_{2z}\Theta$
        & $(k_x,k_y,-k_z)$ \\[3pt]
        $S_{4z}$
        & $C_{4z}^{-1}\Theta$
        & $(-k_y,k_x,-k_z)$ \\[3pt]
        $S_6$
        & $C_3^{-1}\Theta$
        & $(-k_y,-k_z,-k_x)$ \\
        \bottomrule
    \end{tabular}
\end{table}

All the symmetries listed in Table~\ref{tab:point}
reverse the orientation of the Brillouin zone.
More generally, we consider {\zb 3D}
insulators with two valence and two conduction
bands, vanishing first Chern numbers, and a
symmetry satisfying
\begin{equation}
    G H(\bm k)G^{-1}=H(R\bm k),
    \qquad \det R=-1,
    \label{eq:orientation}
\end{equation}
where $G$ is a momentum-independent unitary or
antiunitary operator in the chosen orbital basis
and $R\in O(3)$ describes its action on momentum.
Such a symmetry quantizes the axion angle to
$0$ or $\pi$ modulo $2\pi$.

As shown in Appendix~E of the
Supplemental Material~\cite{SM}, the same symmetry
also ensures the vanishing of the Abelian
Chern--Simons integral in Eq.~\eqref{eq:iab-main}.
Furthermore, the Chern--Simons integrals of the
complementary valence and conduction subspaces
satisfy
\begin{equation}
    P_3^v+P_3^c\equiv0\pmod{1}.
    \label{eq:axion_complement_main}
\end{equation}
Consequently, in the nontrivial axion phase with
$\theta_{\mathrm{CS}}=\pi$, both Chern--Simons
integrals are quantized to $1/2$ modulo integers.

Since the local quantum geometric inequality in
Eq.~\eqref{eq:local-main} holds independently of
time-reversal symmetry, the derivation in
Sec.~\ref{sec:bound} remains valid.
We therefore obtain the same lower bound on the
quantum volume for this class of axion insulators,
\begin{equation}
    \VQ\geq\frac{\pi^2}{\sqrt{2}}.
    \label{eq:axion-main}
\end{equation}

\section{Discussion}
\label{sec:discussion}

The quantum volume bounds established in
Secs.~\ref{sec:bound} and~\ref{sec:axion} raise
the question of whether the half quantization of
the Chern--Simons integral alone is sufficient to
enforce a nonzero quantum volume.
In this section, we discuss two examples in which
the Chern--Simons axion angle is quantized to $\pi$,
while the quantum volume vanishes identically.

\subsection{Hopf insulators}

We first consider a two-band Hopf insulator with
vanishing first Chern numbers
\cite{MooreRanWen2008Hopf}.
The valence-band projector takes the form
$P_{\mathrm H}=(1-\hat{\bm n}\cdot\bm\sigma)/2$,
where $\hat{\bm n}$ is a three-component unit vector.
Since the occupied states define a map from the
3D Brillouin zone to $S^2$, the
quantum metric satisfies
\begin{equation}
    g_{ij}=\frac14
    \partial_i\hat{\bm n}\cdot\partial_j\hat{\bm n},
    \qquad \det g=0.
    \label{eq:hopf_metric}
\end{equation}
The quantum volume therefore vanishes identically.

The Chern--Simons integral, however, is related to
the integer-valued Hopf invariant $\chi$ through
\begin{equation}
    P_3=\frac{1}{8\pi^2}
    \int_{\BZ}A\wedge\dd A
    =\frac{\chi}{2}\pmod{1},
    \label{eq:hopf_CS}
\end{equation}
where $A$ is the Abelian Berry connection of the
occupied band.
An odd Hopf invariant thus gives
$\theta_{\mathrm{CS}}=\pi$.

To understand this result within the framework of
Sec.~\ref{sec:bound}, we add one occupied and one
unoccupied atomic band to the Hopf insulator.
The resulting four-band projector
$P=P_{\mathrm H}\oplus1\oplus0$
has the same quantum metric and Chern--Simons
integral as the original two-band system.
In the direct-sum basis, the valence-band Berry
connection is $\operatorname{diag}(A,0)$.
Consequently, the Abelian Chern--Simons integral
in Eq.~\eqref{eq:iab-main} accounts for the entire
Chern--Simons integral, yielding
\begin{equation}
    \int_{\BZ}p_3^v(\bm k;a)\,\dd^3k
    \equiv P_3-I
    \equiv0\pmod{1}.
    \label{eq:hopf_reference}
\end{equation}
Indeed, both local densities $p_3^v$ and $p_3^c$
vanish identically wherever they are defined,
as follows from the linear dependence of the
three projector derivatives.
This example illustrates the role of the condition
$I=0$ in establishing the quantum volume bound.

\subsection{Axion insulators protected by half
translation and time reversal}

The quantum volume bound derived in this work
is formulated in a fixed periodic orbital basis,
in which $H(\bm k+\bm G)=H(\bm k)$ and ordinary
momentum derivatives are used to evaluate both
the quantum metric and the Chern--Simons integral.

For antiferromagnetic topological insulators
protected by the combined symmetry
$S=\Theta\tau_{1/2}$, where $\tau_{1/2}$ denotes
a translation by half a magnetic lattice period,
the orbital embedding plays an essential role
in the quantization of the Chern--Simons axion
angle~\cite{MongEssinMoore2010,Varjas2015Glide}.
When the orbital positions are incorporated into
the Bloch basis, the Hamiltonian satisfies
\begin{equation}
    H(\bm k+\bm G)
    =e^{-\ii\bm G\cdot\hat{\bm r}}
    H(\bm k)
    e^{\ii\bm G\cdot\hat{\bm r}},
    \label{eq:embedded_boundary}
\end{equation}
where $\bm G$ is a reciprocal lattice vector and
$\hat{\bm r}$ denotes the orbital positions within
the magnetic unit cell.

The distinction between these two boundary
conditions can be illustrated by considering
two decoupled Chern insulator layers located at
$z_+=0$ and $z_-=1/2$, in units of the magnetic
lattice period.
The two layers are related by time reversal and
carry opposite Chern numbers,
$C_+=1$ and $C_-=-1$.
In a periodic orbital basis, the Bloch Hamiltonian
takes the form
\begin{equation}
    H_{\mathrm L}(\bm k)=
    \begin{pmatrix}
        h_+(\bm k_\parallel)&0\\
        0&h_-(\bm k_\parallel)
    \end{pmatrix},
    \label{eq:layer_hamiltonian}
\end{equation}
where $\bm k_\parallel=(k_x,k_y)$.

Since the Hamiltonian is independent of $k_z$
and the total Chern number vanishes, we can choose
a smooth periodic basis of the valence subspace
that is independent of $k_z$.
It follows immediately that $\VQ=0$ and that
the Chern--Simons integral evaluated in this
periodic orbital basis, without accounting for
the orbital positions, vanishes.

Upon including the orbital positions, the Hamiltonian
matrix remains unchanged in the decoupled limit.
The Bloch states, however, acquire a relative phase
of $\pi$ between the two layers upon traversing
the Brillouin zone along $k_z$.
The corresponding Chern--Simons axion angle is
determined by the layer-resolved Chern numbers
weighted by their positions
\cite{VarnavaSouzaVanderbilt2020},
\begin{equation}
\begin{aligned}
    \theta_{\mathrm{CS}}
    &=-2\pi(z_+C_++z_-C_-)\\
    &=\pi\pmod{2\pi}.
\end{aligned}
\label{eq:layerCS}
\end{equation}
Meanwhile, the valence-band projector remains
independent of $k_z$, and the quantum volume
continues to vanish.
In this example, the nontrivial axion angle
originates entirely from the relative positions
of the two Chern layers.

These two examples demonstrate that the half
quantization of the Chern--Simons integral alone
is insufficient to enforce a nonzero quantum volume.
They highlight the role of two conditions underlying
our derivation, namely, the vanishing of the Abelian
Chern--Simons integral and the use of a fixed periodic
orbital basis in evaluating both the quantum volume
and the Chern--Simons integral.
The applicability of the quantum volume bound to
other classes of axion insulators therefore requires
a case-by-case analysis.

\section{Summary and conclusion}
\label{sec:summary}

In summary, we have established a lower bound
on the quantum volume of {\zb 3D}
class-AII insulators with two valence and two
conduction bands in terms of the strong $\Ztwo$
invariant.
We have demonstrated that the bound can be
saturated by a lattice Hamiltonian with finite-range
hopping and identified a necessary condition for
saturation in terms of the Abelian Berry curvature.

We have further extended the bound to a class
of axion insulators protected by crystalline
symmetries.
Whether the same bound persists for an arbitrary
number of valence and conduction bands remains
an open question.

\medskip
\begin{acknowledgments}
{\zb W.W. and Z.Y.  acknowledge support from the Fundamental and Interdisciplinary Disciplines Breakthrough Plan of the Ministry of Education of China (Grant No. JYB2025XDXM403) and the Guangdong Basic and Applied Basic Research Foundation (Grant No. 2023B1515040023).}
\end{acknowledgments}

\section*{AI Use Disclosure}

The authors used ChatGPT and Codex (OpenAI) to
assist with the literature search, analytical
derivations, manuscript preparation, and the
development and execution of numerical codes.
The authors have reviewed and independently
verified the AI-assisted content and take full
responsibility for the accuracy and integrity
of this work.

\nocite{smAIIsGawedzki2016,smAIIsHuang2026,
smAIIsKhare2021,smAIIsNobori2025,smAIIsFreed2013}

\bibliography{references,supplement-aii}

\end{document}


\title{Supplemental Material for ``Quantum Geometric Bound
in 3D Class-AII Topological Insulators''}

\author{Wenyun Wu}
\affiliation{Guangdong Provincial Key Laboratory of Magnetoelectric Physics and Devices,
State Key Laboratory of Optoelectronic Materials and Technologies, School of Physics, Sun Yat-Sen University, Guangzhou 510275, China}

\author{Zhongbo Yan}
\email{yanzhb5@mail.sysu.edu.cn}
\affiliation{Guangdong Provincial Key Laboratory of Magnetoelectric Physics and Devices,
State Key Laboratory of Optoelectronic Materials and Technologies, School of Physics, Sun Yat-Sen University, Guangzhou 510275, China}

\date{\today}
\maketitle

\appendix
\input{appendices}

\IfFileExists{references.bib}
  {\bibliography{references,\jobname-aii}}
  {\bibliography{\jobname-aii}}

%% file: appendices.tex
\section*{Overview of the proof}

In this Supplemental Material, we derive a lower bound on
the quantum volume $\VQ$ of three-dimensional class-AII
insulators with two valence and two conduction bands,
\begin{equation}
    \VQ \geq \frac{\pi^2}{\sqrt{2}}\,\nu_0,
    \label{eq:volume_bound}
\end{equation}
where $\nu_0\in\{0,1\}$ is the strong $\Ztwo$ topological
invariant.

The strong $\Ztwo$ invariant is related to the Chern--Simons
integral $P_3$ of the valence bands by
\begin{equation}
    P_3 \equiv \frac{\nu_0}{2} \pmod{1},
    \label{eq:strong_index}
\end{equation}
as reviewed in Appendix~\ref{app:conventions}.
Although $P_3$ is gauge invariant modulo integers, the
corresponding local Chern--Simons density depends on the
choice of the Bloch states. This gauge dependence makes
it difficult to establish a direct relation between the
local Chern--Simons density and the gauge-invariant
quantum metric.

To overcome this difficulty, we introduce a
momentum-independent reference state $\ket{a}$ and project
it onto the valence and conduction subspaces at each
momentum. For almost every choice of $\ket{a}$, both
projections can be normalized smoothly over the entire
Brillouin zone. Using these normalized states, we construct
two local densities, denoted by $p_3^v(\bm{k};a)$ and
$p_3^c(\bm{k};a)$, respectively, as detailed in
Appendix~\ref{app:reference}.

An important property of these two densities is that
their integrals over the Brillouin zone satisfy
\begin{equation}
    \int_{\BZ}p_3^v(\bm{k};a)\,\dd^3k
    \equiv
    \int_{\BZ}p_3^c(\bm{k};a)\,\dd^3k
    \equiv P_3\pmod{1}.
    \label{eq:topological_relation}
\end{equation}
This relation is established in
Appendices~\ref{app:reference} and~\ref{app:topology}.

While different choices of the reference state $\ket{a}$
lead to different local distributions of the two densities,
their integrals remain unchanged modulo integers.
We exploit this freedom by averaging the absolute values
of both densities over all possible reference states.
As shown in Appendix~\ref{app:geometry}, the resulting
average satisfies the following inequality at each momentum,
\begin{equation}
    \frac{1}{2}\mathbb{E}_a
    \left[
        \left|p_3^v(\bm{k};a)\right|
        +\left|p_3^c(\bm{k};a)\right|
    \right]
    \leq
    \frac{\sqrt{\det g(\bm{k})}}{\sqrt{2}\pi^2},
    \label{eq:local_geometric_bound}
\end{equation}
where $g(\bm{k})$ is the quantum metric of the valence
subspace and $\mathbb{E}_a$ denotes the uniform average
over normalized reference states $\ket{a}\in\mathbb{C}^4$.

For a strong topological insulator with $\nu_0=1$,
Eqs.~\eqref{eq:strong_index} and
\eqref{eq:topological_relation} imply that the absolute
value of each integral in Eq.~\eqref{eq:topological_relation}
is at least $1/2$. Integrating
Eq.~\eqref{eq:local_geometric_bound} over the Brillouin
zone and applying the triangle inequality then yields
the quantum volume bound in Eq.~\eqref{eq:volume_bound}.
We further demonstrate in Appendix~\ref{app:topology}
that this bound can be saturated.


\section{Quantum geometry and topological invariants in class AII}
\label{app:conventions}

\subsection{Quantum metric and quantum volume}
\label{sec:metric}

We consider a three-dimensional four-band Bloch Hamiltonian
$H(\bm{k})$ with two valence bands and two conduction bands
separated by a finite energy gap. The projection operators
onto the valence and conduction subspaces are given by
\begin{equation}
    P(\bm{k})=\sum_{n=1}^{2}
    \ket{v_n(\bm{k})}\bra{v_n(\bm{k})},
    \qquad
    Q(\bm{k})=1-P(\bm{k}),
    \label{eq:projectors}
\end{equation}
where $\ket{v_n(\bm{k})}$ and $\ket{c_n(\bm{k})}$,
with $n=1,2$, form orthonormal bases of the valence
and conduction subspaces, respectively. In the following,
we suppress the momentum dependence whenever no ambiguity
arises.

The non-Abelian Berry connection and Berry curvature
of the valence bands are defined as
\begin{align}
    (A_i^v)_{mn}
    &=-\ii\langle v_m|\partial_i v_n\rangle,
    \label{eq:berry_connection}\\
    F_{ij}^v
    &=\partial_i A_j^v-\partial_j A_i^v
    +\ii[A_i^v,A_j^v],
    \label{eq:connection}
\end{align}
where $\partial_i=\partial/\partial k_i$,
$i,j=x,y,z$ denote momentum directions, and
$m,n=1,2$ label the basis states within each subspace.
The corresponding quantities $A_i^c$ and $F_{ij}^c$
for the conduction bands are defined analogously.

The Abelian Berry curvature of the valence subspace
is given by the trace of the non-Abelian Berry curvature,
\begin{equation}
\begin{aligned}
    \Omega_{ij}
    &=\Tr F_{ij}^v=-\Tr F_{ij}^c\\
    &=-\ii\Tr\left(P[\partial_iP,\partial_jP]\right).
\end{aligned}
\label{eq:abelian_curvature}
\end{equation}

The quantum geometric tensor of the valence subspace
is defined as
\begin{equation}
\begin{aligned}
    \mathcal G_{ij}
    &=\sum_{n=1}^{2}
    \langle\partial_i v_n|(1-P)|\partial_j v_n\rangle\\
    &=\Tr\left[P(\partial_iP)(\partial_jP)\right]\\
    &=g_{ij}+\frac{\ii}{2}\Omega_{ij},
\end{aligned}
\label{eq:qgt}
\end{equation}
where the real part defines the quantum metric,
\begin{equation}
\begin{aligned}
    g_{ij}
    &=\Rea\mathcal G_{ij}\\
    &=\frac{1}{2}\Tr(\partial_iP\,\partial_jP)
    =\frac{1}{2}\Tr(\partial_iQ\,\partial_jQ).
\end{aligned}
\label{eq:metric}
\end{equation}
Thus, the valence and conduction subspaces share
the same quantum metric.

The quantum volume $\VQ$ is obtained by integrating
the local volume element $\sqrt{\det g(\bm{k})}\,\dd^3k$
over the entire Brillouin zone,
\begin{equation}
    \VQ=\int_{\BZ}\sqrt{\det g(\bm{k})}\,\dd^3k.
    \label{eq:quantum_volume}
\end{equation}

\subsection{Chern--Simons invariant and strong \texorpdfstring{$\Ztwo$}{Z2} index}
\label{sec:CS}

A Bloch Hamiltonian in symmetry class AII satisfies
time-reversal symmetry,
\begin{equation}
    \Theta H(\bm{k})\Theta^{-1}=H(-\bm{k}),
    \qquad
    \Theta^2=-1,
    \label{eq:TR}
\end{equation}
where $\Theta$ is the antiunitary time-reversal operator.
The corresponding transformation of the valence-band
projector, $\Theta P(\bm{k})\Theta^{-1}=P(-\bm{k})$,
implies that the Abelian Berry curvature is odd under
time reversal,
\begin{equation}
    \Omega_{ij}(-\bm{k})=-\Omega_{ij}(\bm{k}).
    \label{eq:TR_curvature}
\end{equation}
Consequently, all first Chern numbers vanish, and
globally smooth and periodic Bloch frames exist for
both the valence and conduction subspaces.
These frames need not respect time-reversal symmetry.

For a smooth and periodic choice of the valence-band
Bloch states, we introduce the Bloch frame
$U_v=(\ket{v_1},\ket{v_2})$.
The non-Abelian Berry connection and curvature
can then be expressed in differential-form notation as
\begin{align}
    A^v
    &=-\ii U_v^\dagger\dd U_v
    =A_i^v\,\dd k_i,
    \nonumber\\
    F^v
    &=\dd A^v+\ii A^v\wedge A^v
    =\frac12 F_{ij}^v\,\dd k_i\wedge\dd k_j,
    \label{eq:berry_forms}
\end{align}
where $\dd$ and $\wedge$ denote the exterior
derivative and the wedge product, respectively,
and repeated momentum indices are summed over.
The same conventions apply to the conduction-band
Berry connection $A^c$ and curvature $F^c$.

The Chern--Simons integral of the valence bands
is defined as
\begin{equation}
    P_3=
    \frac{1}{8\pi^2}
    \int_{\BZ}
    \Tr\left(
    A^v\wedge F^v
    -\frac{\ii}{3}A^v\wedge A^v\wedge A^v
    \right)
    \pmod{1}.
    \label{eq:CS}
\end{equation}

In the presence of time-reversal symmetry, $P_3$
is quantized to either $0$ or $1/2$ modulo integers
and determines the strong $\Ztwo$ topological
invariant $\nu_0$ through Eq.~\eqref{eq:strong_index}
\cite{smAIIsWang2010,smAIIsGawedzki2016}.

\subsection{Interband representation of quantum geometry}
\label{sec:normalized}

To facilitate the derivation of the local quantum geometric
bound, we express the quantum metric and the Berry curvature
in terms of the interband matrix elements of the projector
derivatives. Following Ref.~\cite{smAIIsHuang2026},
we regard the rank-two projector $P(\bm{k})$ as a map
from the Brillouin zone to the complex Grassmannian
$\Gr_2(\mathbb{C}^4)$. At each momentum, the derivatives
$\partial_xP$, $\partial_yP$, and $\partial_zP$ define
three tangent vectors to the Grassmannian.

At a fixed momentum $\bm{k}$, we choose orthonormal
bases $\{\ket{e_1^v},\ket{e_2^v}\}$ and
$\{\ket{e_1^c},\ket{e_2^c}\}$ of the valence and
conduction subspaces, respectively.
These bases are chosen independently of the
reference state $\ket{a}$ introduced in
Appendix~\ref{app:reference}.

Differentiating $P^2=P$ yields
$P(\partial_iP)P=Q(\partial_iP)Q=0$.
Consequently, in the ordered basis
$(\ket{e_1^v},\ket{e_2^v},\ket{e_1^c},\ket{e_2^c})$,
the projector derivatives take the
block-off-diagonal form
\begin{equation}
\begin{aligned}
    \partial_iP &=
    \begin{pmatrix}
        0 & X_i^\dagger\\
        X_i & 0
    \end{pmatrix},\\
    (X_i)_{mn}
    &=\bra{e_m^c}\partial_iP\ket{e_n^v},
    \qquad m,n=1,2.
\end{aligned}
\label{eq:X}
\end{equation}
Here $X_i$ is a complex $2\times2$ matrix mapping
the valence subspace to the conduction subspace,
and $X_i^\dagger$ maps the conduction subspace
to the valence subspace.

Substituting Eq.~\eqref{eq:X} into Eqs.~\eqref{eq:qgt}
and \eqref{eq:metric}, we obtain
\begin{equation}
\begin{aligned}
    \mathcal G_{ij}
    &=\Tr(X_i^\dagger X_j),\\
    g_{ij}
    &=\Rea\Tr(X_i^\dagger X_j),\\
    \Omega_{ij}
    &=2\Ima\Tr(X_i^\dagger X_j).
\end{aligned}
\label{eq:qgt_tangent}
\end{equation}
Similarly, in the same bases, the non-Abelian
Berry curvatures of the valence and conduction
subspaces can be expressed as
\begin{equation}
\begin{aligned}
    F_{ij}^v
    &=-\ii\left(
        X_i^\dagger X_j-X_j^\dagger X_i
    \right),\\
    F_{ij}^c
    &=-\ii\left(
        X_i X_j^\dagger-X_j X_i^\dagger
    \right).
\end{aligned}
\label{eq:curv}
\end{equation}

Equation~\eqref{eq:qgt_tangent} shows that the quantum
metric is the Gram matrix of the three tangent vectors
represented by $X_x$, $X_y$, and $X_z$ with respect to
the real inner product $\Rea\Tr(X_i^\dagger X_j)$.
Accordingly, $\sqrt{\det g}$ measures the volume of
the parallelepiped spanned by these three tangent vectors.

For the local estimates in Appendix~\ref{app:geometry},
it is convenient to work with orthonormal tangent vectors.
At a fixed momentum with $\det g>0$, we choose the
principal axes of the quantum metric as the local
coordinate directions, such that
\begin{equation}
    g_{ij}=\lambda_i\delta_{ij},
    \qquad
    \lambda_i>0,
    \label{eq:principal_axes}
\end{equation}
where $\lambda_x$, $\lambda_y$, and $\lambda_z$
are the eigenvalues of the quantum metric and
$\delta_{ij}$ is the Kronecker delta.
The normalized tangent vectors are then given by
\begin{equation}
    \widehat X_i=\frac{X_i}{\sqrt{\lambda_i}},
    \qquad
    \Rea\Tr(\widehat X_i^\dagger\widehat X_j)
    =\delta_{ij}.
    \label{eq:unit}
\end{equation}
This normalization allows us to separate the local
volume factor
$\sqrt{\lambda_x\lambda_y\lambda_z}=\sqrt{\det g}$
from the geometric quantities entering the subsequent
estimates. The principal axes are chosen to preserve
the orientation of the original momentum coordinates.
The case $\det g=0$ is treated separately in
Appendix~\ref{sec:degenerate}.

In the following, a hat denotes a quantity evaluated
along the normalized tangent directions, obtained by
replacing $X_i$ with $\widehat X_i$ in
Eqs.~\eqref{eq:qgt_tangent} and \eqref{eq:curv}.
In particular, the normalized quantum geometric tensor
takes the form
\begin{equation}
\begin{aligned}
    \widehat{\mathcal G}_{ij}
    &=\Tr(\widehat X_i^\dagger\widehat X_j)\\
    &=\frac{\mathcal G_{ij}}
    {\sqrt{\lambda_i\lambda_j}}\\
    &=\delta_{ij}
    +\frac{\ii}{2}\widehat\Omega_{ij}.
\end{aligned}
\label{eq:normalized_qgt}
\end{equation}
Taking the determinant gives
\begin{equation}
    \det\widehat{\mathcal G}
    =\frac{\det\mathcal G}
    {\lambda_x\lambda_y\lambda_z}
    =\frac{\det\mathcal G}{\det g}.
    \label{eq:normalized_determinant}
\end{equation}



\providecommand{\ket}[1]{\lvert #1\rangle}
\providecommand{\bra}[1]{\langle #1\rvert}
\providecommand{\Rea}{\operatorname{Re}}
\providecommand{\Ima}{\operatorname{Im}}

\section{Reference-state representation of the Chern--Simons invariant}
\label{app:reference}

To establish a relation between the Chern--Simons integral
and the quantum volume, we first construct two local densities
$p_3^v(\bm k;a)$ and $p_3^c(\bm k;a)$ associated with the valence
and conduction subspaces, respectively. Their integrals reproduce
the Chern--Simons invariant modulo integers, while their absolute
values can be estimated by averaging over a momentum-independent
reference state $\ket a$.

\subsection{Projected reference states}

Consider a momentum-independent reference state
$\ket a=(a_1,a_2,a_3,a_4)^{\mathsf T}\in\mathbb C^4$
in a fixed orbital basis.
The normalization condition
$\sum_{\alpha=1}^4|a_\alpha|^2=1$
defines the unit sphere $S^7$.
Projecting $\ket a$ onto the valence and conduction
subspaces, we obtain
\begin{equation}
    \ket{v_1}
    =\frac{P\ket a}{\sqrt{\bra a P\ket a}},
    \qquad
    \ket{c_1}
    =\frac{Q\ket a}{\sqrt{\bra a Q\ket a}}.
    \label{eq:reference}
\end{equation}

At each momentum $\bm k$, the condition $P\ket a=0$
restricts $\ket a$ to the unit sphere $S^3$ of the
two-dimensional complex conduction subspace.
As $\bm k$ varies over the Brillouin zone, the set of
pairs $(\bm k,\ket a)$ satisfying this condition forms
a manifold of dimension $3+3=6$.
Its projection onto $S^7$ therefore has measure zero.
The same argument applies to $Q\ket a=0$.
Consequently, almost every fixed reference state
defines smooth periodic states $\ket{v_1}$ and
$\ket{c_1}$ throughout the Brillouin zone.

Time-reversal symmetry ensures that the first Chern
numbers of both band subspaces vanish.
Since $\ket{v_1}$ and $\ket{c_1}$ are globally defined,
their orthogonal complements within the respective
band subspaces also have vanishing first Chern numbers.
We can therefore complete the projected states into
smooth periodic orthonormal frames,
\begin{equation}
    U_v=(\ket{v_1},\ket{v_2}),
    \qquad
    U_c=(\ket{c_1},\ket{c_2}).
    \label{eq:reference_frames}
\end{equation}

For a given reference state $\ket a$, the states
$\ket{v_1}$ and $\ket{c_1}$ are uniquely determined
by Eq.~\eqref{eq:reference}, whereas $\ket{v_2}$ and
$\ket{c_2}$ retain independent $U(1)$ gauge freedoms.
In the following subsection, we construct two local
densities that are independent of these remaining
gauge freedoms.

\subsection{Reformulation of the Chern--Simons integral}

For a given reference state $\ket a$, the projected
state $\ket{v_1}$ and its momentum derivatives are
uniquely determined.
Since $(A_i^v)_{12}=(A_i^v)_{21}^*$, the only element
of the Berry connection that explicitly involves the
momentum derivative of $\ket{v_2}$ is
$(A_i^v)_{22}=-\ii\langle v_2|\partial_i v_2\rangle$.
To facilitate the reference-state average, we therefore
seek an equivalent expression for the Chern--Simons
integral that eliminates this dependence.

We first consider the valence subspace and suppress
the superscript $v$ on the Berry connection and
curvature for brevity.
The subscripts $m,n=1,2$ of $A_{mn}$ and $F_{mn}$
label the two basis states in $U_v$.

Since the diagonal elements $A_{11}$ and $A_{22}$
are scalar-valued one-forms, their wedge products
with themselves vanish, i.e.,
$A_{11}\wedge A_{11}=A_{22}\wedge A_{22}=0$.
For a two-dimensional band subspace, the cubic term
in Eq.~\eqref{eq:CS} reduces to
\begin{equation}
    \Tr(A\wedge A\wedge A)
    =
    3(A_{11}-A_{22})
    \wedge A_{12}\wedge A_{21}.
    \label{eq:CS_cubic}
\end{equation}
Using the diagonal elements of the Berry curvature
in Eq.~\eqref{eq:berry_forms},
\begin{align}
    F_{11}
    &=\dd A_{11}+\ii A_{12}\wedge A_{21},
    \nonumber\\
    F_{22}
    &=\dd A_{22}-\ii A_{12}\wedge A_{21},
    \label{eq:diagonal_curvature}
\end{align}
we find that the cubic term cancels the corresponding
contributions from $A_{11}\wedge F_{11}$ and
$A_{22}\wedge F_{22}$, yielding
\begin{align}
    \Tr\left(
    A\wedge F-\frac{\ii}{3}A\wedge A\wedge A
    \right)
    =
    A_{11}\wedge\dd A_{11}
    +A_{22}\wedge\dd A_{22}
    +A_{12}\wedge F_{21}
    +A_{21}\wedge F_{12}.
    \label{eq:CS_expansion}
\end{align}

To eliminate the remaining dependence on $A_{22}$,
we use the fact that the Abelian Chern--Simons
integral vanishes under time-reversal symmetry,
\begin{equation}
    I=\frac{1}{8\pi^2}
    \int_{\BZ}\Tr A\wedge\Tr F=0,
    \label{eq:abelian_vanish_B}
\end{equation}
as proved in Appendix~\ref{app:topology}.
Since $\Tr F=\dd\Tr A$, expanding
Eq.~\eqref{eq:abelian_vanish_B} and integrating
by parts over the periodic Brillouin zone gives
\begin{align}
    \int_{\BZ}
    \left(
        A_{11}\wedge\dd A_{11}
        +A_{22}\wedge\dd A_{22}
    \right)
    &=
    -\int_{\BZ}
    \left(
        A_{11}\wedge\dd A_{22}
        +A_{22}\wedge\dd A_{11}
    \right)
    \nonumber\\
    &=
    -2\int_{\BZ}A_{11}\wedge\dd A_{22}
    \nonumber\\
    &=
    -2\int_{\BZ}A_{11}\wedge
    \left(F_{22}+\ii A_{12}\wedge A_{21}\right),
    \label{eq:CS_diagonal}
\end{align}
where the last equality follows from
Eq.~\eqref{eq:diagonal_curvature}.

Combining Eqs.~\eqref{eq:CS_expansion} and
\eqref{eq:CS_diagonal}, we obtain
\begin{equation}
    \int_{\BZ}p_3^v(\bm{k};a)\,\dd^3k
    \equiv P_3-I=P_3\pmod{1},
    \label{eq:CS_reference}
\end{equation}
where the last equality follows from
Eq.~\eqref{eq:abelian_vanish_B}.
The local density $p_3^v(\bm{k};a)$ is given by
\begin{align}
    8\pi^2p_3^v(\bm k;a)\,\dd^3k
    ={}
    A_{12}\wedge F_{21}
    +A_{21}\wedge F_{12}
    -2A_{11}\wedge F_{22}
    -2\ii A_{11}\wedge A_{12}\wedge A_{21}.
    \label{eq:local_density}
\end{align}
Here $\dd^3k=\dd k_x\wedge\dd k_y\wedge\dd k_z$.

Under the residual $U(1)$ gauge transformation
$\ket{v_2}\rightarrow e^{\ii\chi(\bm k)}\ket{v_2}$,
the off-diagonal elements transform as
\begin{align}
    A_{12}&\rightarrow e^{\ii\chi}A_{12},
    &A_{21}&\rightarrow e^{-\ii\chi}A_{21},
    \nonumber\\
    F_{12}&\rightarrow e^{\ii\chi}F_{12},
    &F_{21}&\rightarrow e^{-\ii\chi}F_{21},
\end{align}
while $A_{11}$ and $F_{22}$ remain unchanged.
The phase factors cancel separately in each term
of Eq.~\eqref{eq:local_density}.
Consequently, $p_3^v(\bm k;a)$ is independent of
the phase choice of $\ket{v_2}$ and is uniquely
determined by the reference state $\ket a$ and
the projector $P(\bm k)$.

The same construction for the conduction subspace
defines the local density $p_3^c(\bm k;a)$.
As established in Appendix~\ref{app:topology},
the valence and conduction subspaces share the
same strong $\Ztwo$ invariant. Consequently,
for almost every fixed reference state $\ket a$,
we have
\begin{equation}
    \int_{\BZ}p_3^v(\bm k;a)\,\dd^3k
    \equiv
    \int_{\BZ}p_3^c(\bm k;a)\,\dd^3k
    \equiv P_3\pmod{1}.
    \label{eq:congruences}
\end{equation}
These relations hold for almost every fixed
reference state $\ket a$.

\subsection{Interband representation of the local densities}
\label{sec:projector_density}

As discussed in Appendix~A, both the quantum metric
and the Berry curvature can be expressed in terms
of the interband matrices $X_i$.
To establish a relation between the local densities
and the quantum metric, we now express the remaining
Berry connection elements in terms of the same
interband matrices.

We first consider the valence subspace and recall
the local density in Eq.~\eqref{eq:local_density},
\begin{align*}
    8\pi^2p_3^v\,\dd^3k
    ={}&
    \underbrace{
    A_{12}\wedge F_{21}
    +A_{21}\wedge F_{12}
    -2A_{11}\wedge F_{22}
    }_{\text{Terms linear in the Berry curvature}}
    \\
    &\underbrace{
    -2\ii A_{11}\wedge A_{12}\wedge A_{21}
    }_{\text{Term cubic in the Berry connection}}.
\end{align*}
The two independent Berry connection elements
appearing in this expression are
\begin{equation}
    (A_i^v)_{11}
    =-\ii\langle v_1|\partial_i v_1\rangle,
    \qquad
    (A_i^v)_{21}
    =-\ii\langle v_2|\partial_i v_1\rangle,
    \label{eq:connection_elements}
\end{equation}
with $(A_i^v)_{12}=(A_i^v)_{21}^*$.
Both elements are determined by the projection
of $\partial_i\ket{v_1}$ onto the valence subspace.
This naturally introduces the covariant derivative
\begin{align}
    D_i\ket{v_1}
    &\equiv P\partial_i\ket{v_1}
    \nonumber\\
    &=
    \ket{v_1}\langle v_1|\partial_i v_1\rangle
    +\ket{v_2}\langle v_2|\partial_i v_1\rangle
    \nonumber\\
    &=
    \ii(A_i^v)_{11}\ket{v_1}
    +\ii(A_i^v)_{21}\ket{v_2}.
    \label{eq:covariant_connection}
\end{align}
Similarly, we define
$D_i\ket{c_1}=Q\partial_i\ket{c_1}$
for the conduction subspace.

For the terms linear in the Berry curvature,
using $\Omega_{jk}=\Tr F_{jk}^v$, we have
\begin{equation}
    \Omega_{jk}I_2-F_{jk}^v
    =
    \begin{pmatrix}
        (F_{jk}^v)_{22}&-(F_{jk}^v)_{12}\\
        -(F_{jk}^v)_{21}&(F_{jk}^v)_{11}
    \end{pmatrix}.
    \label{eq:curvature_matrix}
\end{equation}
Combining Eqs.~\eqref{eq:covariant_connection}
and \eqref{eq:curvature_matrix} gives
\begin{align}
    &-2\Ima
    \bra{v_1}
    (\Omega_{jk}I_2-F_{jk}^v)
    D_i\ket{v_1}
    \nonumber\\
    &\quad =
    -2\Rea\left[
    (A_i^v)_{11}(F_{jk}^v)_{22}
    -(A_i^v)_{21}(F_{jk}^v)_{12}
    \right]
    \nonumber\\
    &\quad =
    (A_i^v)_{12}(F_{jk}^v)_{21}
    +(A_i^v)_{21}(F_{jk}^v)_{12}
    -2(A_i^v)_{11}(F_{jk}^v)_{22}.
    \label{eq:curvature_D}
\end{align}
Summing over the three cyclic permutations of
$(i,j,k)=(x,y,z)$ reproduces all three terms
linear in the Berry curvature in
Eq.~\eqref{eq:local_density}.

We next consider the term cubic in the Berry
connection.
Separating the real and imaginary parts of
$(A_i^v)_{21}$, we rewrite
Eq.~\eqref{eq:covariant_connection} as
\begin{equation}
    D_i\ket{v_1}
    =
    (A_i^v)_{11}\,\ii\ket{v_1}
    -\Ima(A_i^v)_{21}\ket{v_2}
    +\Rea(A_i^v)_{21}\,\ii\ket{v_2}.
    \label{eq:real_coordinates}
\end{equation}

We regard the two-dimensional complex valence
subspace as a four-dimensional real vector space
with inner product $\Rea\langle u|w\rangle$.
In the basis
$(\ket{v_1},\ii\ket{v_1},\ket{v_2},\ii\ket{v_2})$,
the three nonvanishing components of
$D_i\ket{v_1}$ in Eq.~\eqref{eq:real_coordinates}
give
\begin{align}
    &\det_{\mathbb R}
    \left[
    \ket{v_1},
    D_x\ket{v_1},
    D_y\ket{v_1},
    D_z\ket{v_1}
    \right]\dd^3k
    \nonumber\\
    &\quad =
    A_{11}\wedge(-\Ima A_{21})
    \wedge\Rea A_{21}
    \nonumber\\
    &\quad =
    A_{11}\wedge\Rea A_{21}
    \wedge\Ima A_{21},
    \label{eq:real_determinant}
\end{align}
where $\det_{\mathbb R}$ denotes the determinant
of the four real column vectors.

Since $A_{12}=A_{21}^*$, we have
\begin{align*}
    A_{12}\wedge A_{21}
    &=
    (\Rea A_{21}-\ii\Ima A_{21})
    \wedge
    (\Rea A_{21}+\ii\Ima A_{21})
    \\
    &=2\ii\Rea A_{21}\wedge\Ima A_{21}.
\end{align*}
The cubic term can therefore be expressed as
\begin{align}
    &-2\ii A_{11}\wedge A_{12}\wedge A_{21}
    \nonumber\\
    &\quad =
    4\det_{\mathbb R}
    \left[
    \ket{v_1},
    D_x\ket{v_1},
    D_y\ket{v_1},
    D_z\ket{v_1}
    \right]\dd^3k.
    \label{eq:cubic_D}
\end{align}

Combining Eqs.~\eqref{eq:curvature_D} and
\eqref{eq:cubic_D}, we obtain
\begin{align}
    p_3^v
    ={}&
    \frac{1}{2\pi^2}
    \det_{\mathbb R}
    \left[
    \ket{v_1},
    D_x\ket{v_1},
    D_y\ket{v_1},
    D_z\ket{v_1}
    \right]
    \nonumber\\
    &-\frac{1}{4\pi^2}
    \Ima\sum_{\mathrm{cyc}}
    \bra{v_1}
    (\Omega_{jk}I_2-F_{jk}^v)
    D_i\ket{v_1},
    \label{eq:density_D}
\end{align}
where the cyclic sum runs over
$(i,j,k)=(x,y,z),(y,z,x),(z,x,y)$.
The corresponding expression for $p_3^c$ follows
by replacing $\ket{v_1}$, $F_{jk}^v$, and
$\Omega_{jk}$ with $\ket{c_1}$, $F_{jk}^c$, and
$-\Omega_{jk}$, respectively.

The remaining step is to express the covariant
derivatives in terms of the interband matrices $X_i$.
Using the projected states defined in
Eq.~\eqref{eq:reference}, we decompose the reference
state as
\begin{equation}
    \ket a
    =\cos\theta\,\ket{v_1}
    +\sin\theta\,\ket{c_1},
    \qquad
    0\leq\theta\leq\frac{\pi}{2},
    \label{eq:reference_decomposition}
\end{equation}
where
\begin{equation}
    \cos\theta=\sqrt{\bra a P\ket a},
    \qquad
    \sin\theta=\sqrt{\bra a Q\ket a}.
    \label{eq:reference_angle}
\end{equation}

Since $\ket a$ is independent of momentum,
differentiating $\ket{v_1}=P\ket a/\cos\theta$
gives
\begin{align}
    D_i\ket{v_1}
    &=
    P\partial_i
    \left(\frac{P\ket a}{\cos\theta}\right)
    \nonumber\\
    &=
    \frac{P(\partial_iP)\ket a}{\cos\theta}
    -\ket{v_1}
    \frac{\partial_i\cos\theta}{\cos\theta}.
    \label{eq:D_reference}
\end{align}
Using $P+Q=1$ and $P(\partial_iP)P=Q(\partial_iP)Q=0$,
we obtain
\begin{align}
    P(\partial_iP)\ket a
    &=P(\partial_iP)Q\ket a
    =\sin\theta\,X_i^\dagger\ket{c_1},
    \nonumber\\
    \partial_i\cos\theta
    &=\frac{\bra a\partial_iP\ket a}{2\cos\theta}
    =\frac{\Rea\bra a P(\partial_iP)Q\ket a}{\cos\theta}
    =\sin\theta\,\Rea\bra{v_1}X_i^\dagger\ket{c_1}.
    \label{eq:projection_derivatives}
\end{align}
Together with $\partial_iQ=-\partial_iP$,
these relations yield
\begin{align}
    D_i\ket{v_1}
    &=
    \tan\theta
    \left[
    X_i^\dagger\ket{c_1}
    -\ket{v_1}
    \Rea\bra{v_1}X_i^\dagger\ket{c_1}
    \right],
    \nonumber\\
    D_i\ket{c_1}
    &=
    -\cot\theta
    \left[
    X_i\ket{v_1}
    -\ket{c_1}
    \Rea\bra{c_1}X_i\ket{v_1}
    \right].
    \label{eq:projected_D}
\end{align}

Upon substituting Eq.~\eqref{eq:projected_D} into
Eq.~\eqref{eq:density_D}, the component proportional
to $\ket{v_1}$ gives a repeated column in the
determinant and hence vanishes.
Its contribution to the second term also vanishes
because the expectation value
$\bra{v_1}(\Omega_{jk}I_2-F_{jk}^v)\ket{v_1}$
is real.
The same argument applies to the conduction subspace.

Introducing the two matrices
\begin{align}
    K_v&=
    \sum_{\mathrm{cyc}}
    (\Omega_{jk}I_2-F_{jk}^v)X_i^\dagger,
    \nonumber\\
    K_c&=
    \sum_{\mathrm{cyc}}
    (-\Omega_{jk}I_2-F_{jk}^c)X_i,
    \label{eq:K}
\end{align}
we arrive at
\begin{align}
    p_3^v(\bm k;a)
    ={}&
    \frac{\tan^3\theta}{2\pi^2}
    \det_{\mathbb R}
    \left[
    \ket{v_1},
    X_x^\dagger\ket{c_1},
    X_y^\dagger\ket{c_1},
    X_z^\dagger\ket{c_1}
    \right]
    \nonumber\\
    &-\frac{\tan\theta}{4\pi^2}
    \Ima\bra{v_1}K_v\ket{c_1},
    \nonumber\\[4pt]
    p_3^c(\bm k;a)
    ={}&
    -\frac{\cot^3\theta}{2\pi^2}
    \det_{\mathbb R}
    \left[
    \ket{c_1},
    X_x\ket{v_1},
    X_y\ket{v_1},
    X_z\ket{v_1}
    \right]
    \nonumber\\
    &+\frac{\cot\theta}{4\pi^2}
    \Ima\bra{c_1}K_c\ket{v_1}.
    \label{eq:reference_density}
\end{align}

Here $X_i^\dagger\ket{c_1}$ belongs to the valence
subspace, whereas $X_i\ket{v_1}$ belongs to the
conduction subspace. Thus, the four columns of
each determinant belong to the same two-dimensional
complex subspace, regarded as a four-dimensional
real vector space.

At a fixed momentum, the interband matrices and
Berry curvatures are evaluated in the fixed bases
introduced in Eq.~\eqref{eq:X}, independently of
$\ket a$. The reference-state dependence of both
local densities is therefore entirely contained in
$\theta$, $\ket{v_1}$, and $\ket{c_1}$.

\subsection{Averaging over reference states}
\label{sec:spherical_average}

We now evaluate the reference-state average of
$|p_3^v|$ and $|p_3^c|$ at a fixed momentum $\bm k$.
According to Eq.~\eqref{eq:reference_decomposition},
the reference state $\ket a$ is parametrized by
the angle $\theta$ and two normalized states
$\ket{v_1}$ and $\ket{c_1}$ in the valence and
conduction subspaces, respectively.

At fixed $\bm k$, the orthogonality of the two
band subspaces gives the following line element
on the unit sphere $S^7$,
\begin{align}
    \dd s_{S^7}^2
    &=\langle\dd a|\dd a\rangle
    \nonumber\\
    &=\dd\theta^2
    +\cos^2\theta\,\langle\dd v_1|\dd v_1\rangle
    +\sin^2\theta\,\langle\dd c_1|\dd c_1\rangle.
    \label{eq:reference_line_element}
\end{align}
Here the differentials describe variations of
the reference state at fixed momentum.
Since $\ket{v_1}$ and $\ket{c_1}$ each lie on
a unit three-sphere, the corresponding surface
element is
\begin{equation}
    \dd\Omega_7(a)
    =
    \cos^3\theta\sin^3\theta\,\dd\theta\,
    \dd\Omega_3(v_1)\,\dd\Omega_3(c_1),
    \label{eq:reference_volume_element}
\end{equation}
where $\dd\Omega_d$ denotes the surface element
of the unit sphere $S^d$.
Using $\Vol(S^3)=2\pi^2$ and $\Vol(S^7)=\pi^4/3$,
we obtain the normalized uniform measure
\begin{equation}
    \frac{\dd\Omega_7(a)}{\Vol(S^7)}
    =
    12\cos^3\theta\sin^3\theta\,\dd\theta\,
    \frac{\dd\Omega_3(v_1)}{2\pi^2}
    \frac{\dd\Omega_3(c_1)}{2\pi^2}.
    \label{eq:reference_measure}
\end{equation}

The factorization of the measure implies that
$\theta$, $\ket{v_1}$, and $\ket{c_1}$ are
statistically independent.
We denote the corresponding normalized averages by
$\mathbb E_\theta$, $\mathbb E_{v_1}$, and
$\mathbb E_{c_1}$, respectively, such that
\begin{equation}
    \mathbb E_a
    =
    \mathbb E_\theta
    \mathbb E_{v_1}
    \mathbb E_{c_1}.
    \label{eq:average_decomposition}
\end{equation}

We first consider the valence-band contribution.
Applying the triangle inequality to
Eq.~\eqref{eq:reference_density} and separating
the average over $\theta$, we obtain
\begin{align}
    \mathbb E_a|p_3^v|
    \leq{}&
    \frac{\mathbb E_\theta[\tan^3\theta]}{2\pi^2}
    \mathbb E_{v_1,c_1}
    \left|
    \det_{\mathbb R}
    \left[
    \ket{v_1},
    X_x^\dagger\ket{c_1},
    X_y^\dagger\ket{c_1},
    X_z^\dagger\ket{c_1}
    \right]
    \right|
    \nonumber\\
    &+
    \frac{\mathbb E_\theta[\tan\theta]}{4\pi^2}
    \mathbb E_{v_1,c_1}
    \left|
    \Ima\bra{v_1}K_v\ket{c_1}
    \right|,
    \label{eq:average_triangle}
\end{align}
where $\mathbb E_{v_1,c_1}
=\mathbb E_{v_1}\mathbb E_{c_1}$.
The two angular averages follow directly from
Eq.~\eqref{eq:reference_measure},
\begin{align}
    \mathbb E_\theta[\tan^3\theta]
    &=
    12\int_0^{\pi/2}
    \sin^6\theta\,\dd\theta
    =\frac{15\pi}{8},
    \nonumber\\
    \mathbb E_\theta[\tan\theta]
    &=
    12\int_0^{\pi/2}
    \sin^4\theta\cos^2\theta\,\dd\theta
    =\frac{3\pi}{8}.
    \label{eq:theta_average}
\end{align}

We next perform the average over $\ket{v_1}$
at fixed $\ket{c_1}$.
In an arbitrary orthonormal basis of the valence
subspace, the normalized state $\ket{v_1}$ can be
written as
\begin{equation}
    \ket{v_1}
    =
    \begin{pmatrix}
        x_1+\ii x_2\\
        x_3+\ii x_4
    \end{pmatrix},
    \qquad
    \sum_{\alpha=1}^4x_\alpha^2=1,
    \label{eq:spinor_coordinates}
\end{equation}
where $x_\alpha$ are real.
The uniform distribution of $\ket{v_1}$ on $S^3$
is invariant under rotations of these four real
coordinates.
Choosing any coordinate axis as the polar axis
and writing $x_\alpha=\cos\phi$, we obtain
\begin{align}
    \mathbb E_{v_1}|x_\alpha|
    &=
    \frac{1}{2\pi^2}
    \int_{S^2}\dd\Omega_2
    \int_0^\pi
    |\cos\phi|\sin^2\phi\,\dd\phi
    \nonumber\\
    &=\frac{4}{3\pi},
    \qquad \alpha=1,2,3,4.
    \label{eq:S3_average}
\end{align}

We first apply Eq.~\eqref{eq:S3_average} to the
term involving the Berry curvature.
For fixed $\ket{c_1}$, $K_v\ket{c_1}$ is a fixed
vector in the valence subspace.
We can therefore choose the first basis vector
parallel to $K_v\ket{c_1}$, with the second basis
vector orthogonal to it.
In this basis,
\begin{equation}
    K_v\ket{c_1}
    =
    \begin{pmatrix}
        \lambda\\
        0
    \end{pmatrix},
    \qquad
    \lambda=
    \sqrt{\bra{c_1}K_v^\dagger K_v\ket{c_1}}.
    \label{eq:Kv_coordinates}
\end{equation}
The basis is held fixed throughout the average
over $\ket{v_1}$.
Using Eq.~\eqref{eq:spinor_coordinates}, we have
\begin{align}
    \Ima\bra{v_1}K_v\ket{c_1}
    &=
    \Ima\left[
    \begin{pmatrix}
        x_1-\ii x_2 & x_3-\ii x_4
    \end{pmatrix}
    \begin{pmatrix}
        \lambda\\0
    \end{pmatrix}
    \right]
    \nonumber\\
    &=-\lambda x_2.
    \label{eq:Kv_projection}
\end{align}
Consequently,
\begin{align}
    \mathbb E_{v_1}
    \left|\Ima\bra{v_1}K_v\ket{c_1}\right|
    &=\lambda\mathbb E_{v_1}|x_2|
    \nonumber\\
    &=\frac{4}{3\pi}
    \sqrt{\bra{c_1}K_v^\dagger K_v\ket{c_1}}.
    \label{eq:curvature_average}
\end{align}
This equality also holds trivially when
$K_v\ket{c_1}=0$.

The determinant term in Eq.~\eqref{eq:average_triangle}
can be treated in a similar manner.
For fixed $\ket{c_1}$, the three vectors
$X_x^\dagger\ket{c_1}$,
$X_y^\dagger\ket{c_1}$, and
$X_z^\dagger\ket{c_1}$ are fixed in the
four-dimensional real representation of the
valence subspace.
By rotational invariance of the uniform measure
on $S^3$, we can independently choose an
orthonormal coordinate system in which the fourth
axis is perpendicular to all three vectors.
Their fourth components then vanish, and expanding
the determinant along the last row gives
\begin{align}
    &\left|
    \det_{\mathbb R}
    \left[
    \ket{v_1},
    X_x^\dagger\ket{c_1},
    X_y^\dagger\ket{c_1},
    X_z^\dagger\ket{c_1}
    \right]
    \right|
    \nonumber\\
    &\quad =
    \left|
    \det
    \begin{pmatrix}
        x_1&\ast&\ast&\ast\\
        x_2&\ast&\ast&\ast\\
        x_3&\ast&\ast&\ast\\
        x_4&0&0&0
    \end{pmatrix}
    \right|
    \nonumber\\
    &\quad =|x_4|J_v(c_1),
    \label{eq:det_coordinates}
\end{align}
where the asterisks denote fixed real matrix
elements and $J_v(c_1)$ is the absolute value
of the corresponding $3\times3$ minor.
Geometrically, $J_v(c_1)$ is the three-dimensional
volume spanned by the last three column vectors
and is given by the square root of their Gram
determinant,
\begin{equation}
    J_v(c_1)
    =
    \sqrt{
    \det\left[
    \Rea\bra{c_1}X_iX_j^\dagger\ket{c_1}
    \right]_{i,j=x,y,z}
    }.
    \label{eq:Jv}
\end{equation}
Applying Eq.~\eqref{eq:S3_average} again, we obtain
\begin{align}
    &\mathbb E_{v_1}
    \left|
    \det_{\mathbb R}
    \left[
    \ket{v_1},
    X_x^\dagger\ket{c_1},
    X_y^\dagger\ket{c_1},
    X_z^\dagger\ket{c_1}
    \right]
    \right|
    \nonumber\\
    &\quad =
    J_v(c_1)\mathbb E_{v_1}|x_4|
    =\frac{4}{3\pi}J_v(c_1).
    \label{eq:det_average}
\end{align}

Substituting Eqs.~\eqref{eq:theta_average},
\eqref{eq:curvature_average}, and
\eqref{eq:det_average} into
Eq.~\eqref{eq:average_triangle}, we find
\begin{align}
    \mathbb E_a|p_3^v|
    &\leq
    \frac{1}{2\pi^2}
    \frac{15\pi}{8}
    \frac{4}{3\pi}
    \mathbb E_{c_1}J_v(c_1)
    \nonumber\\
    &\quad+
    \frac{1}{4\pi^2}
    \frac{3\pi}{8}
    \frac{4}{3\pi}
    \mathbb E_{c_1}
    \sqrt{\bra{c_1}K_v^\dagger K_v\ket{c_1}}
    \nonumber\\
    &=
    \frac{5}{4\pi^2}\mathbb E_{c_1}J_v(c_1)
    +\frac{1}{8\pi^2}
    \mathbb E_{c_1}
    \sqrt{\bra{c_1}K_v^\dagger K_v\ket{c_1}}.
    \label{eq:averaged_valence}
\end{align}

Since $\ket{c_1}$ is uniformly distributed on the
unit sphere of the conduction subspace, we have
\begin{equation}
    \mathbb E_{c_1}
    \left[\ket{c_1}\bra{c_1}\right]
    =\frac12 I_2.
    \label{eq:state_average}
\end{equation}
Recalling the definition of $\lambda$ in
Eq.~\eqref{eq:Kv_coordinates}, the Cauchy--Schwarz
inequality gives
$\mathbb E_{c_1}[\lambda]
\leq\sqrt{\mathbb E_{c_1}[\lambda^2]}$.
Together with Eq.~\eqref{eq:state_average}, this yields
\begin{align}
    \mathbb E_{c_1}
    \sqrt{\bra{c_1}K_v^\dagger K_v\ket{c_1}}
    &\leq
    \sqrt{\mathbb E_{c_1}
    \bra{c_1}K_v^\dagger K_v\ket{c_1}}
    \nonumber\\
    &=
    \sqrt{\Tr\left[
    K_v^\dagger K_v
    \mathbb E_{c_1}
    \left(\ket{c_1}\bra{c_1}\right)
    \right]}
    \nonumber\\
    &=
    \sqrt{\frac12\Tr(K_v^\dagger K_v)}.
    \label{eq:K_average}
\end{align}
Combining Eqs.~\eqref{eq:averaged_valence}
and \eqref{eq:K_average} yields
\begin{equation}
    \mathbb E_a|p_3^v|
    \leq
    \frac{5}{4\pi^2}\mathbb E_{c_1}J_v(c_1)
    +\frac{1}{8\sqrt2\pi^2}
    \sqrt{\Tr(K_v^\dagger K_v)}.
    \label{eq:valence_bound}
\end{equation}

The conduction-band contribution follows by
interchanging the valence and conduction subspaces
and replacing $\theta$ with $\pi/2-\theta$.
Since the measure in Eq.~\eqref{eq:reference_measure}
is invariant under this transformation, we obtain
\begin{equation}
    \mathbb E_a|p_3^c|
    \leq
    \frac{5}{4\pi^2}\mathbb E_{v_1}J_c(v_1)
    +\frac{1}{8\sqrt2\pi^2}
    \sqrt{\Tr(K_c^\dagger K_c)},
    \label{eq:conduction_bound}
\end{equation}
where
\begin{equation}
    J_c(v_1)
    =
    \sqrt{
    \det\left[
    \Rea\bra{v_1}X_i^\dagger X_j\ket{v_1}
    \right]_{i,j=x,y,z}
    }.
    \label{eq:Jc}
\end{equation}

According to Eq.~\eqref{eq:congruences}, the
valence- and conduction-band densities yield
the same topological lower bound on the absolute
values of their integrals.
Combining the two contributions also allows us
to exploit the relations between the Berry
curvatures of the complementary band subspaces.

Averaging Eqs.~\eqref{eq:valence_bound} and
\eqref{eq:conduction_bound} and applying the
Cauchy--Schwarz inequality, we arrive at
\begin{align}
    &\frac12\mathbb E_a
    \left(|p_3^v|+|p_3^c|\right)
    \nonumber\\
    &\quad\leq
    \frac{5}{8\pi^2}
    \left[
    \mathbb E_{c_1}J_v(c_1)
    +\mathbb E_{v_1}J_c(v_1)
    \right]
    \nonumber\\
    &\qquad+
    \frac{1}{16\sqrt2\pi^2}
    \left[
    \sqrt{\Tr(K_v^\dagger K_v)}
    +\sqrt{\Tr(K_c^\dagger K_c)}
    \right]
    \nonumber\\
    &\quad\leq
    \frac{5}{4\pi^2}\overline J
    +\frac{1}{8\sqrt2\pi^2}\overline K,
    \label{eq:reduction}
\end{align}
where
\begin{align}
    \overline J
    &=
    \frac12
    \left[
    \mathbb E_{c_1}J_v(c_1)
    +\mathbb E_{v_1}J_c(v_1)
    \right],
    \nonumber\\
    \overline K
    &=
    \sqrt{
    \frac{
    \Tr(K_v^\dagger K_v)
    +\Tr(K_c^\dagger K_c)
    }{2}
    }.
    \label{eq:JK}
\end{align}
In the last inequality of Eq.~\eqref{eq:reduction},
we have used the elementary inequality
\begin{equation}
    \frac{\sqrt{x}+\sqrt{y}}{2}
    \leq
    \sqrt{\frac{x+y}{2}},
    \qquad x,y\geq0.
\end{equation}

In Appendix~\ref{app:geometry}, we establish
upper bounds on $\overline J$ and $\overline K$
in terms of the quantum volume element
$\sqrt{\det g}$.

\section{Local bound in terms of the quantum volume}
\label{app:geometry}

In Appendix~\ref{app:reference}, we reduced the
reference-state average of the absolute values of
the two densities to an upper bound involving
$\overline J$ and $\overline K$. We now relate
both quantities to the original quantum volume
element $\sqrt{\det g}$.

Throughout this Appendix, we first consider
$\det g>0$ and use the orthonormal tangent
directions introduced in Appendix~\ref{app:conventions}.
The quantum geometric tensor in these directions
is given by
\begin{equation}
    \widehat{\mathcal G}_{ij}
    =\Tr(\widehat X_i^\dagger\widehat X_j)
    =\delta_{ij}+\frac{\ii}{2}\widehat\Omega_{ij}.
    \label{eq:normalized_QGT}
\end{equation}
The relative contribution of the Abelian Berry
curvature to the quantum geometric tensor can be
characterized by
\begin{equation}
    \mu^2
    =1-\frac{\det\mathcal G}{\det g}
    =1-\det\widehat{\mathcal G}
    =\frac14\left(
        \widehat\Omega_{xy}^2
        +\widehat\Omega_{yz}^2
        +\widehat\Omega_{zx}^2
    \right),
    \label{eq:mu}
\end{equation}
where $0\leq\mu^2\leq1$ follows from the positive
semidefiniteness of the quantum geometric tensor.

We will establish the following two bounds,
\begin{equation}
    \overline J
    \leq\frac{\sqrt{\det g}}{2\sqrt2}
    \left(1-\frac{\mu^2}{24}\right),
    \qquad
    \overline K
    \leq\sqrt{\det g}\sqrt{9+\mu^2}.
    \label{eq:targets}
\end{equation}
The dependence on $\mu^2$ is essential in combining
these estimates. The reduction in the upper bound
on $\overline J$ compensates for the increase in
the upper bound on $\overline K$.

\subsection{Gram determinants and spherical averages}
\label{sec:Jbound}

We begin with the two volume elements entering
$\overline J$ in Eq.~\eqref{eq:JK},
\begin{align}
    J_v(c_1)
    &=
    \sqrt{\det\left[
        \operatorname{Re}
        \langle c_1|X_iX_j^\dagger|c_1\rangle
    \right]},
    \nonumber\\
    J_c(v_1)
    &=
    \sqrt{\det\left[
        \operatorname{Re}
        \langle v_1|X_i^\dagger X_j|v_1\rangle
    \right]}.
    \label{eq:J_original}
\end{align}
Our first step is to separate the original quantum
volume element $\sqrt{\det g}$ from the dependence
on the reference state $|a\rangle$.

At a fixed momentum, we choose an orthonormal basis
$\{|e_1^c\rangle,|e_2^c\rangle\}$ of the conduction
subspace independent of $|a\rangle$ and write
\begin{equation}
    |c_1\rangle
    =z_1|e_1^c\rangle+z_2|e_2^c\rangle,
    \qquad |z_1|^2+|z_2|^2=1.
    \label{eq:c1_expansion}
\end{equation}
In this basis,
\begin{equation}
    |c_1\rangle\langle c_1|
    =
    \begin{pmatrix}
        |z_1|^2&z_1z_2^*\\
        z_2z_1^*&|z_2|^2
    \end{pmatrix}
    =\frac12(I_2+\bm n\cdot\bm\sigma),
    \label{eq:spinor_expansion}
\end{equation}
where $\bm\sigma=(\sigma_x,\sigma_y,\sigma_z)$ denotes
the Pauli matrices in the fixed basis
$\{|e_1^c\rangle,|e_2^c\rangle\}$ introduced in
Eq.~\eqref{eq:c1_expansion}, and $\bm n$ is a real
unit vector with components
\begin{equation*}
    n_\alpha=
    \begin{pmatrix}z_1^*&z_2^*\end{pmatrix}
    \sigma_\alpha
    \begin{pmatrix}z_1\\z_2\end{pmatrix}.
\end{equation*}
Throughout this Appendix, $\alpha,\beta$ label
the three Pauli matrices and $i,j,k$ label
the three momentum directions.

As discussed in Appendix~\ref{app:reference},
the spinor $(z_1,z_2)^{\mathsf T}$ is uniformly
distributed over $S^3$. Since its overall phase
drops out of Eq.~\eqref{eq:spinor_expansion},
the corresponding average reduces to a uniform
average over $\bm n\in S^2$. Explicitly, writing
$(z_1,z_2)=e^{\ii\gamma}
(\cos(\vartheta/2),e^{\ii\varphi}\sin(\vartheta/2))$,
we have
$\bm n=(\sin\vartheta\cos\varphi,
\sin\vartheta\sin\varphi,\cos\vartheta)$
and
\begin{equation}
    \frac{\dd\Omega_3}{2\pi^2}
    =
    \frac{\dd\gamma}{2\pi}
    \frac{\sin\vartheta\,\dd\vartheta\,
    \dd\varphi}{4\pi}.
    \label{eq:S3_S2_measure}
\end{equation}

Since $J_v(c_1)$ is independent of the overall
phase $\gamma$, integrating out $\gamma$ in
Eq.~\eqref{eq:S3_S2_measure} reduces the average
$\mathbb E_{c_1}J_v(c_1)$ to a uniform average
over the unit sphere $S^2$, which we denote by
\begin{equation*}
    \mathbb E_{\bm n}[\cdots]
    \equiv
    \frac{1}{4\pi}\int_{S^2}(\cdots)\,
    \dd\Omega_2(\bm n),
    \qquad
    \dd\Omega_2(\bm n)
    =\sin\vartheta\,\dd\vartheta\,\dd\varphi.
\end{equation*}
The same reduction applies to
$\mathbb E_{v_1}J_c(v_1)$ by expanding
$|v_1\rangle$ in a fixed orthonormal basis
of the valence subspace.

\emph{Decomposition of the quantum metric.}---
Substituting Eq.~\eqref{eq:spinor_expansion}
into the matrix elements defining $J_v(c_1)$
gives
\begin{align}
    &\operatorname{Re}
    \langle c_1|X_iX_j^\dagger|c_1\rangle
    \nonumber\\
    &\quad=
    \frac12\operatorname{Re}\Tr
    \left[
        (I_2+\bm n\cdot\bm\sigma)
        X_iX_j^\dagger
    \right]
    \nonumber\\
    &\quad=
    \frac12g_{ij}
    +\frac12\sum_\alpha n_\alpha
    \operatorname{Re}\Tr
    (\sigma_\alpha X_iX_j^\dagger),
    \label{eq:metric_expansion}
\end{align}
where $g_{ij}=\operatorname{Re}\Tr(X_iX_j^\dagger)$.
The identity component thus recovers half of the
original quantum metric, while the Pauli components
account for the dependence on the reference state.

An analogous expansion of $|v_1\rangle$ in a fixed
basis of the valence subspace gives
\begin{equation}
    \operatorname{Re}
    \langle v_1|X_i^\dagger X_j|v_1\rangle
    =
    \frac12g_{ij}
    +\frac12\sum_\alpha n_\alpha
    \operatorname{Re}\Tr
    (\sigma_\alpha X_i^\dagger X_j).
    \label{eq:metric_expansion_c}
\end{equation}
Here and below, $\bm n$ denotes the integration
variable on the unit sphere in the respective
band subspace.

We can therefore separate the reference-state
dependence of the two volume elements by writing
\begin{align}
    J_v(c_1)
    &=\frac1{2\sqrt2}
    \sqrt{\det(g+\Delta g^{(v)})},
    \nonumber\\
    J_c(v_1)
    &=\frac1{2\sqrt2}
    \sqrt{\det(g+\Delta g^{(c)})},
    \label{eq:J_metric}
\end{align}
where
\begin{align}
    \Delta g^{(v)}_{ij}
    &=
    \sum_\alpha n_\alpha
    \operatorname{Re}\Tr
    (\sigma_\alpha X_iX_j^\dagger),
    \nonumber\\
    \Delta g^{(c)}_{ij}
    &=
    \sum_\alpha n_\alpha
    \operatorname{Re}\Tr
    (\sigma_\alpha X_i^\dagger X_j).
    \label{eq:delta_g}
\end{align}
Both deviations have vanishing spherical averages
since $\mathbb E_{\bm n}[n_\alpha]=0$.

To extract the original quantum volume element
from Eq.~\eqref{eq:J_metric}, we factor out the
quantum metric according to
\begin{equation}
    g+\Delta g^{(v)}
    =
    g^{1/2}
    \left(
        I_3+g^{-1/2}\Delta g^{(v)}g^{-1/2}
    \right)
    g^{1/2},
    \label{eq:metric_factorization}
\end{equation}
and similarly for $\Delta g^{(c)}$.
This introduces the dimensionless real symmetric
matrices
\begin{equation}
    H_v=g^{-1/2}\Delta g^{(v)}g^{-1/2},
    \qquad
    H_c=g^{-1/2}\Delta g^{(c)}g^{-1/2}.
    \label{eq:H}
\end{equation}

In the principal axes of the quantum metric,
$g_{ij}=\lambda_i\delta_{ij}$, this normalization
amounts to dividing each matrix element by
$\sqrt{\lambda_i\lambda_j}$.
Recalling that $\widehat X_i=X_i/\sqrt{\lambda_i}$,
we obtain
\begin{align}
    (H_v)_{ij}
    &=
    \frac{\Delta g^{(v)}_{ij}}
    {\sqrt{\lambda_i\lambda_j}}
    =
    \sum_\alpha n_\alpha
    \operatorname{Re}\Tr
    (\sigma_\alpha\widehat X_i\widehat X_j^\dagger),
    \nonumber\\
    (H_c)_{ij}
    &=
    \frac{\Delta g^{(c)}_{ij}}
    {\sqrt{\lambda_i\lambda_j}}
    =
    \sum_\alpha n_\alpha
    \operatorname{Re}\Tr
    (\sigma_\alpha\widehat X_i^\dagger\widehat X_j).
    \label{eq:H_expansion}
\end{align}
Taking the determinant of
Eq.~\eqref{eq:metric_factorization} gives
\begin{equation}
    \det(g+\Delta g^{(v)})
    =\det g\,\det(I_3+H_v),
    \label{eq:det_factorization}
\end{equation}
with the same relation holding for the conduction
subspace. The two volume elements thus take the form
\begin{align}
    J_v(c_1)
    &=\frac{\sqrt{\det g}}{2\sqrt2}
    \sqrt{\det(I_3+H_v)},
    \nonumber\\
    J_c(v_1)
    &=\frac{\sqrt{\det g}}{2\sqrt2}
    \sqrt{\det(I_3+H_c)}.
    \label{eq:JH}
\end{align}
The original quantum volume element is now common
to both expressions. It remains to bound the
spherical averages of the two dimensionless
factors in Eq.~\eqref{eq:JH}.

\emph{Determinant inequality.}---
The linear dependence of $H_v$ and $H_c$ on
$\bm n$ in Eq.~\eqref{eq:H_expansion} implies
\begin{equation}
    H_v(-\bm n)=-H_v(\bm n),
    \qquad
    H_c(-\bm n)=-H_c(\bm n).
    \label{eq:H_inversion}
\end{equation}
Since opposite points on the unit sphere have
equal statistical weights, we can pair the
contributions from $\bm n$ and $-\bm n$ in
each spherical average,
\begin{equation}
    \mathbb E_{\bm n}\sqrt{\det(I_3+H)}
    =
    \mathbb E_{\bm n}
    \frac{
        \sqrt{\det(I_3+H)}
        +\sqrt{\det(I_3-H)}
    }{2},
    \label{eq:paired_average}
\end{equation}
where $H$ denotes either $H_v$ or $H_c$.

Both $I_3+H$ and $I_3-H$ are positive
semidefinite, as they correspond to the normalized
Gram matrices evaluated at $\bm n$ and $-\bm n$,
respectively. Consequently, all eigenvalues
of $H$ lie in $[-1,1]$.

For a $3\times3$ matrix, the determinant has
the expansion
\begin{equation}
    \det(I_3\pm H)
    =
    1\pm\Tr H
    +\frac12\left[
        (\Tr H)^2-\Tr(H^2)
    \right]
    \pm\det H.
    \label{eq:det_expansion}
\end{equation}
Pairing the two determinants eliminates the
linear and cubic terms, leaving
\begin{equation}
    \det(I_3+H)+\det(I_3-H)
    =
    2+(\Tr H)^2-\Tr(H^2).
    \label{eq:det_sum}
\end{equation}
Their product is
$\det(I_3+H)\det(I_3-H)=\det(I_3-H^2)$.
Since the eigenvalues of $I_3-H^2$ lie between
zero and one, the arithmetic--geometric mean
inequality gives
\begin{align}
    \sqrt{\det(I_3-H^2)}
    &\leq
    \left[
        \frac{\Tr(I_3-H^2)}{3}
    \right]^{3/2}
    \nonumber\\
    &=
    \left[1-\frac13\Tr(H^2)\right]^{3/2}
    \nonumber\\
    &\leq
    1-\frac13\Tr(H^2).
    \label{eq:det_product}
\end{align}

Combining Eqs.~\eqref{eq:det_sum}
and~\eqref{eq:det_product}, we obtain
\begin{align}
    &\left[
    \frac{
        \sqrt{\det(I_3+H)}
        +\sqrt{\det(I_3-H)}
    }{2}
    \right]^2
    \nonumber\\
    &\quad=
    \frac14\left[
        \det(I_3+H)
        +\det(I_3-H)
        +2\sqrt{\det(I_3-H^2)}
    \right]
    \nonumber\\
    &\quad\leq
    1+\frac14(\Tr H)^2
    -\frac5{12}\Tr(H^2).
    \label{eq:paired_square}
\end{align}
Taking the square root and using
$\sqrt{1+x}\leq1+x/2$, we find
\begin{align}
    &\frac{
        \sqrt{\det(I_3+H)}
        +\sqrt{\det(I_3-H)}
    }{2}
    \nonumber\\
    &\quad\leq
    \sqrt{
        1+\frac14(\Tr H)^2
        -\frac5{12}\Tr(H^2)
    }
    \nonumber\\
    &\quad\leq
    1+\frac18(\Tr H)^2
    -\frac5{24}\Tr(H^2).
    \label{eq:paired_root}
\end{align}

Returning to the spherical average in
Eq.~\eqref{eq:paired_average} and substituting
Eq.~\eqref{eq:paired_root}, we obtain
\begin{align}
    \mathbb E_{\bm n}\sqrt{\det(I_3+H)}
    &=
    \mathbb E_{\bm n}
    \frac{
        \sqrt{\det(I_3+H)}
        +\sqrt{\det(I_3-H)}
    }{2}
    \nonumber\\
    &\leq
    1+\frac18
    \mathbb E_{\bm n}[(\Tr H)^2]
    -\frac5{24}
    \mathbb E_{\bm n}[\Tr(H^2)].
    \label{eq:paired}
\end{align}

The reference-state dependence of the averaged
volume is thus controlled by two second moments
of $H_v$ and $H_c$.
Applying Eq.~\eqref{eq:paired} to both volume
elements in Eq.~\eqref{eq:JH}, we arrive at
\begin{align}
    \overline J
    &=
    \frac12\left[
        \mathbb E_{c_1}J_v(c_1)
        +\mathbb E_{v_1}J_c(v_1)
    \right]
    \nonumber\\
    &\leq
    \frac{\sqrt{\det g}}{2\sqrt2}
    \left(1-\frac{5L-3M}{72}\right),
    \label{eq:LMtarget}
\end{align}
where
\begin{align}
    L&=\frac32\left\{
        \mathbb E_{c_1}[\Tr(H_v^2)]
        +\mathbb E_{v_1}[\Tr(H_c^2)]
    \right\},
    \nonumber\\
    M&=\frac32\left\{
        \mathbb E_{c_1}[(\Tr H_v)^2]
        +\mathbb E_{v_1}[(\Tr H_c)^2]
    \right\}.
    \label{eq:LM}
\end{align}

\emph{Evaluation of $M$.}---
In Eq.~\eqref{eq:LM}, $H_v$ depends on $|c_1\rangle$
and $H_c$ on $|v_1\rangle$ only through their respective
unit vectors $\bm n$ in Eq.~\eqref{eq:H_expansion}.
We can thus use $\mathbb E_{\bm n}$ for each average
separately.
For $M$, we first take the trace over the three
momentum directions in Eq.~\eqref{eq:H_expansion},
\begin{equation}
    \Tr H_v
    =\sum_i(H_v)_{ii}
    =\sum_\alpha n_\alpha\Tr\left(
        \sigma_\alpha\sum_i\Xh_i\Xh_i^\dagger
    \right).
    \label{eq:trace_Hv}
\end{equation}
At fixed momentum, the matrices $\widehat X_i$
are evaluated in bases independent of the reference
state. The spherical average therefore acts only
on the components $n_\alpha$. Squaring $\Tr H_v$
therefore introduces the products $n_\alpha n_\beta$.
Rotational symmetry makes the three diagonal averages
equal and the off-diagonal averages zero.
Since $\sum_\alpha n_\alpha^2=1$, we have
\begin{equation}
    \mathbb E_{\bm n}[n_\alpha n_\beta]
    =\frac{1}{4\pi}\int_{S^2}n_\alpha n_\beta\,
    \dd\Omega_2(\bm n)
    =\frac{\delta_{\alpha\beta}}{3}.
    \label{eq:angular_second_moment}
\end{equation}
Thus
\begin{equation}
\begin{aligned}
    3\mathbb E_{\bm n}[(\Tr H_v)^2]
    &=3\sum_{\alpha,\beta}
    \mathbb E_{\bm n}[n_\alpha n_\beta]
    \Tr\left(\sigma_\alpha\sum_i\Xh_i\Xh_i^\dagger\right)
    \Tr\left(\sigma_\beta\sum_j\Xh_j\Xh_j^\dagger\right)\\
    &=\sum_\alpha\left[
    \Tr\left(\sigma_\alpha\sum_i\Xh_i\Xh_i^\dagger\right)
    \right]^2.
\end{aligned}
\label{eq:M_angular}
\end{equation}

To evaluate the sum over $\alpha$, we use the Pauli
expansion of a $2\times2$ matrix $R$,
\begin{equation}
    R=\frac12\Tr(R)I_2
    +\frac12\sum_\alpha\Tr(\sigma_\alpha R)\sigma_\alpha.
    \label{eq:Pauli_expansion}
\end{equation}
Multiplying by $R$ and taking the trace gives
$\sum_\alpha[\Tr(\sigma_\alpha R)]^2
=2\Tr(R^2)-(\Tr R)^2$.
For $R=\sum_i\Xh_i\Xh_i^\dagger$,
$\Tr R=\sum_i\Tr(\Xh_i^\dagger\Xh_i)=3$.
Equation~\eqref{eq:M_angular} then gives
\begin{equation}
\begin{aligned}
    3\mathbb E_{\bm n}[(\Tr H_v)^2]
    &=\sum_\alpha\left[
    \Tr\left(\sigma_\alpha\sum_i\Xh_i\Xh_i^\dagger\right)
    \right]^2
    =2\Tr\left[\left(\sum_i\Xh_i\Xh_i^\dagger\right)^2\right]-9,\\
    3\mathbb E_{\bm n}[(\Tr H_c)^2]
    &=\sum_\alpha\left[
    \Tr\left(\sigma_\alpha\sum_i\Xh_i^\dagger\Xh_i\right)
    \right]^2
    =2\Tr\left[\left(\sum_i\Xh_i^\dagger\Xh_i\right)^2\right]-9,
\end{aligned}
\label{eq:M_valence}
\end{equation}
where the second line follows by interchanging
$\Xh_i$ and $\Xh_i^\dagger$ in Eq.~\eqref{eq:H_expansion}.
Taking half the sum of the two lines yields
\begin{equation}
\begin{aligned}
    M&=\frac32\left\{
    \mathbb E_{\bm n}[(\Tr H_v)^2]
    +\mathbb E_{\bm n}[(\Tr H_c)^2]\right\}\\
    &=\Tr\left[\left(\sum_i\Xh_i\Xh_i^\dagger\right)^2\right]
    +\Tr\left[\left(\sum_i\Xh_i^\dagger\Xh_i\right)^2\right]-9.
\end{aligned}
\label{eq:M}
\end{equation}

\emph{Evaluation of $L$.}---
For $L$, we square each matrix element before summing
over the momentum directions, since $H_v$ and $H_c$
are real and symmetric.
The real part in Eq.~\eqref{eq:H_expansion} selects
the Hermitian part of $\Xh_i\Xh_j^\dagger$,
\begin{equation}
    (H_v)_{ij}
    =\sum_\alpha n_\alpha\Rea\Tr(\sigma_\alpha\Xh_i\Xh_j^\dagger)
    =\sum_\alpha n_\alpha\Tr\left[
    \sigma_\alpha\frac{\Xh_i\Xh_j^\dagger+\Xh_j\Xh_i^\dagger}{2}
    \right].
    \label{eq:Hv_hermitian}
\end{equation}
The trace of this Hermitian part is
$\Rea\Tr(\Xh_i\Xh_j^\dagger)=\delta_{ij}$.
Applying the same spherical average and Pauli sum
to each pair $i,j$ gives
\begin{equation}
\begin{aligned}
    3\mathbb E_{\bm n}[(H_v)_{ij}^2]
    &=\sum_\alpha\left\{\Tr\left[
    \sigma_\alpha\frac{\Xh_i\Xh_j^\dagger+\Xh_j\Xh_i^\dagger}{2}
    \right]\right\}^2\\
    &=\frac12\Tr\left[
    (\Xh_i\Xh_j^\dagger+\Xh_j\Xh_i^\dagger)^2
    \right]-\delta_{ij}^2\\
    &=\Tr(\Xh_i^\dagger\Xh_i\Xh_j^\dagger\Xh_j)
    +\Rea\Tr[(\Xh_i\Xh_j^\dagger)^2]-\delta_{ij}^2\\
    &=\Tr(\Xh_i^\dagger\Xh_i\Xh_j^\dagger\Xh_j)
    +\Rea[(\Gt_{ji})^2]-\delta_{ij}^2
    -2\Rea\left[\det\Xh_i(\det\Xh_j)^*\right]\\
    &=\Tr(\Xh_i^\dagger\Xh_i\Xh_j^\dagger\Xh_j)
    -\frac14\widehat\Omega_{ij}^2
    -2\Rea\left[\det\Xh_i(\det\Xh_j)^*\right].
\end{aligned}
\label{eq:L_element}
\end{equation}
In the last two steps we used
$\Tr(R^2)=(\Tr R)^2-2\det R$ for
$R=\Xh_i\Xh_j^\dagger$ and
$\Tr(\Xh_i\Xh_j^\dagger)=\Gt_{ji}
=\delta_{ij}+\ii\widehat\Omega_{ji}/2$.

For $H_c$, the trace and determinant of $\Xh_i^\dagger\Xh_j$
are the complex conjugates of those of $\Xh_i\Xh_j^\dagger$.
The squared imaginary part of the trace and the real part of
the determinant are unchanged. Hence
\begin{equation}
    3\mathbb E_{\bm n}[(H_c)_{ij}^2]
    =\Tr(\Xh_i\Xh_i^\dagger\Xh_j\Xh_j^\dagger)
    -\frac14\widehat\Omega_{ij}^2
    -2\Rea\left[\det\Xh_i(\det\Xh_j)^*\right].
    \label{eq:L_conduction}
\end{equation}
Upon summation over $i,j$, the two traces in
Eqs.~\eqref{eq:L_element} and~\eqref{eq:L_conduction}
add up to $M+9$ by Eq.~\eqref{eq:M}. We thus obtain
\begin{equation}
\begin{aligned}
    L
    &=\frac32\sum_{i,j}\left\{
    \mathbb E_{\bm n}[(H_v)_{ij}^2]
    +\mathbb E_{\bm n}[(H_c)_{ij}^2]\right\}\\
    &=\frac12\sum_{i,j}\left[
    \Tr(\Xh_i^\dagger\Xh_i\Xh_j^\dagger\Xh_j)
    +\Tr(\Xh_i\Xh_i^\dagger\Xh_j\Xh_j^\dagger)\right]
    -\frac14\sum_{i,j}\widehat\Omega_{ij}^2
    -2\Rea\sum_{i,j}\det\Xh_i(\det\Xh_j)^*\\
    &=\frac{M+9}{2}
    -\frac12\left(\widehat\Omega_{xy}^2
    +\widehat\Omega_{yz}^2+\widehat\Omega_{zx}^2\right)
    -2\Rea\left[
    \left(\sum_i\det\Xh_i\right)
    \left(\sum_j\det\Xh_j\right)^*\right]\\
    &=\frac{M+9}{2}-2\mu^2
    -2\left|\sum_i\det\Xh_i\right|^2.
\end{aligned}
\label{eq:L}
\end{equation}

\subsection{Upper bound on \texorpdfstring{$\overline J$}{J-bar}}
\label{sec:Jbound_moments}

We now show that
\begin{equation}
    5L-3M\geq3\mu^2.
    \label{eq:LMgoal}
\end{equation}
Inserting this inequality into Eq.~\eqref{eq:LMtarget}
gives the bound on $\overline J$ in Eq.~\eqref{eq:targets}.
Together with the bound on $\overline K$ derived below,
it yields the local estimate used to establish
the topological bound on $\VQ$ in Eq.~\eqref{eq:volume_bound}.

Substituting Eq.~\eqref{eq:L} into the combination
$5L-3M$ gives
\begin{equation}
\begin{aligned}
    5L-3M
    &=5\left[
    \frac{M+9}{2}-2\mu^2
    -2\left|\sum_i\det\Xh_i\right|^2
    \right]-3M\\
    &=\frac{45}{2}-10\mu^2-\frac M2
    -10\left|\sum_i\det\Xh_i\right|^2.
\end{aligned}
\label{eq:LM_combination}
\end{equation}

Both $M$ and the determinant term enter
Eq.~\eqref{eq:LM_combination} with negative
coefficients.
We next establish the following two upper bounds,
\begin{align}
    4\left|\sum_i\det\Xh_i\right|^2
    &\leq9-6\mu^2,
    \label{eq:det_bound}\\
    M
    &\leq3+2\mu^2
    -\frac43\left|\sum_i\det\Xh_i\right|^2.
    \label{eq:M_bound}
\end{align}

Both estimates follow from the algebra of
$2\times2$ matrices.
Using $\sigma_y^2=I_2$ and
$\sigma_y\sigma_\alpha^{\mathsf T}\sigma_y
=-\sigma_\alpha$ in the Pauli expansion
of Eq.~\eqref{eq:Pauli_expansion}, we obtain
\begin{equation}
\begin{aligned}
    \sigma_y R^{\mathsf T}\sigma_y
    &=\frac12\Tr(R)I_2
    +\frac12\sum_\alpha
    \Tr(\sigma_\alpha R)
    \sigma_y\sigma_\alpha^{\mathsf T}\sigma_y\\
    &=\frac12\Tr(R)I_2
    -\frac12\sum_\alpha
    \Tr(\sigma_\alpha R)\sigma_\alpha\\
    &=\Tr(R)I_2-R.
\end{aligned}
\label{eq:pauli_transpose}
\end{equation}
Multiplying Eq.~\eqref{eq:pauli_transpose}
by $R$ and taking the trace further gives
\begin{equation}
\begin{aligned}
    \Tr(R^{\mathsf T}\sigma_y R\sigma_y)
    &=\Tr(\sigma_y R^{\mathsf T}\sigma_y R)\\
    &=\Tr\left\{
    [\Tr(R)I_2-R]R
    \right\}\\
    &=(\Tr R)^2-\Tr(R^2)\\
    &=2\det R.
\end{aligned}
\label{eq:pauli_determinant}
\end{equation}

\emph{Upper bound on the determinant term.}---
A direct consequence of Theorem~1.18 of
Ref.~\cite{smAIIsKhare2021} is that, for any
three pairs of complex matrices $A_i$ and $B_i$
of the same size,
\begin{equation}
    \left|\sum_{i=1}^3
    \Tr(A_i^{\mathsf T}B_i)\right|^2
    \leq
    3\sum_{i,j=1}^3
    \Tr(A_i^\dagger A_j)
    \Tr(B_i^\dagger B_j).
    \label{eq:matrix_CS}
\end{equation}
Here $\mathsf T$ denotes the ordinary transpose.
Using Eq.~\eqref{eq:pauli_determinant}
and applying Eq.~\eqref{eq:matrix_CS}
with $A_i=\Xh_i$ and
$B_i=\sigma_y\Xh_i\sigma_y$,
we find
\begin{equation}
\begin{aligned}
    4\left|\sum_i\det\Xh_i\right|^2
    &=\left|\sum_i
    \Tr(\Xh_i^{\mathsf T}\sigma_y\Xh_i\sigma_y)
    \right|^2\\
    &\leq3\sum_{i,j}
    \Tr(\Xh_i^\dagger\Xh_j)
    \Tr\left[
    (\sigma_y\Xh_i\sigma_y)^\dagger
    (\sigma_y\Xh_j\sigma_y)
    \right]\\
    &=3\sum_{i,j}
    [\Tr(\Xh_i^\dagger\Xh_j)]^2\\
    &=3\sum_{i,j}
    \left(\delta_{ij}
    +\frac{\ii}{2}\widehat\Omega_{ij}\right)^2\\
    &=9-6\mu^2,
\end{aligned}
\label{eq:det_bound_proof}
\end{equation}
where we have used the cyclic property of the trace
and Eqs.~\eqref{eq:normalized_QGT} and~\eqref{eq:mu}.

\emph{Upper bound on $M$.}---
Expanding Eq.~\eqref{eq:M} and applying
Eq.~\eqref{eq:pauli_transpose} to
$\Xh_j\Xh_j^\dagger$ and $\Xh_i\Xh_j^\dagger$,
we obtain
\begin{align}
    M
    &=\Tr\left[
    \left(\sum_i\Xh_i\Xh_i^\dagger\right)^2
    \right]
    +\Tr\left[
    \left(\sum_i\Xh_i^\dagger\Xh_i\right)^2
    \right]-9
    \nonumber\\
    &=\sum_{i,j}\Big\{
    \Tr\left[
    \Xh_i^\dagger
    (\Xh_j\Xh_j^\dagger)\Xh_i
    \right]
    +\Tr\left[
    \Xh_i^\dagger
    (\Xh_i\Xh_j^\dagger)\Xh_j
    \right]-1
    \Big\}
    \nonumber\\
    &=\sum_{i,j}\Big\{
    \Tr\left[
    \Xh_i^\dagger
    (I_2-\sigma_y\Xh_j^*
    \Xh_j^{\mathsf T}\sigma_y)\Xh_i
    \right]
    +\Tr\left[
    \Xh_i^\dagger
    (\Gt_{ji}I_2-\sigma_y\Xh_j^*
    \Xh_i^{\mathsf T}\sigma_y)\Xh_j
    \right]-1
    \Big\}
    \nonumber\\
    &=\sum_{i,j}\Big\{
    \Gt_{ji}\Tr(\Xh_i^\dagger\Xh_j)
    -\Tr(\Xh_i^\dagger\sigma_y\Xh_j^*
    \Xh_j^{\mathsf T}\sigma_y\Xh_i)
    -\Tr(\Xh_i^\dagger\sigma_y\Xh_j^*
    \Xh_i^{\mathsf T}\sigma_y\Xh_j)
    \Big\}
    \nonumber\\
    &=\sum_{i,j}|\Gt_{ij}|^2
    -\sum_{i,j}\Tr\left[
    \Xh_i^\dagger\sigma_y\Xh_j^*
    \left(
    \Xh_i^{\mathsf T}\sigma_y\Xh_j
    +\Xh_j^{\mathsf T}\sigma_y\Xh_i
    \right)\sigma_y^2
    \right]
    \nonumber\\
    &=\sum_{i,j}|\Gt_{ij}|^2
    -\sum_{i,j}\Tr\left[
    \Xh_i^\dagger\sigma_y\Xh_j^*
    \left(
    \Xh_i^{\mathsf T}\sigma_y\Xh_j\sigma_y
    +\sigma_y
    (\Xh_i^{\mathsf T}\sigma_y\Xh_j\sigma_y)^{\mathsf T}
    \sigma_y
    \right)\sigma_y
    \right]
    \nonumber\\
    &=\sum_{i,j}|\Gt_{ij}|^2
    -\sum_{i,j}
    \Tr(\Xh_i^{\mathsf T}\sigma_y\Xh_j\sigma_y)
    \Tr(\Xh_i^\dagger\sigma_y\Xh_j^*\sigma_y)
    \nonumber\\
    &=3+2\mu^2
    -\sum_{i,j}
    \Tr(\Xh_i^{\mathsf T}\sigma_y\Xh_j\sigma_y)
    \left[
    \Tr(\Xh_i^{\mathsf T}\sigma_y\Xh_j\sigma_y)
    \right]^*
    \nonumber\\
    &=3+2\mu^2
    -\sum_{i,j}
    \left|
    \Tr(\Xh_i^{\mathsf T}\sigma_y\Xh_j\sigma_y)
    \right|^2
    \nonumber\\
    &\leq3+2\mu^2
    -\sum_i
    \left|
    \Tr(\Xh_i^{\mathsf T}\sigma_y\Xh_i\sigma_y)
    \right|^2
    \nonumber\\
    &\leq3+2\mu^2
    -\frac13\left|
    \sum_i\Tr(\Xh_i^{\mathsf T}\sigma_y\Xh_i\sigma_y)
    \right|^2
    \nonumber\\
    &=3+2\mu^2
    -\frac43\left|\sum_i\det\Xh_i\right|^2.
    \label{eq:M_bound_proof}
\end{align}
Here we have used Eqs.~\eqref{eq:pauli_transpose}
and~\eqref{eq:pauli_determinant}, together with
$\sum_{i,j}|\Gt_{ij}|^2=3+2\mu^2$.
The first inequality follows by dropping the six
nonnegative off-diagonal terms with $i\neq j$
from the sum being subtracted, and the second
follows from the Cauchy--Schwarz inequality.

Substituting the upper bounds in
Eqs.~\eqref{eq:M_bound} and~\eqref{eq:det_bound}
successively into Eq.~\eqref{eq:LM_combination},
we obtain
\begin{equation}
\begin{aligned}
    5L-3M
    &=\frac{45}{2}-10\mu^2-\frac M2
    -10\left|\sum_i\det\Xh_i\right|^2\\
    &\geq21-11\mu^2
    -\frac{28}{3}\left|\sum_i\det\Xh_i\right|^2\\
    &\geq21-11\mu^2-\frac73(9-6\mu^2)
    =3\mu^2.
\end{aligned}
\label{eq:momentbound}
\end{equation}
Together with Eq.~\eqref{eq:LMtarget}, this yields
the desired upper bound on the averaged volume,
\begin{equation}
    \overline J
    \leq
    \frac{\sqrt{\det g}}{2\sqrt2}
    \left(1-\frac{5L-3M}{72}\right)
    \leq
    \frac{\sqrt{\det g}}{2\sqrt2}
    \left(1-\frac{\mu^2}{24}\right).
    \label{eq:finalJ}
\end{equation}

\subsection{Upper bound on \texorpdfstring{$\overline K$}{K-bar}}
\label{sec:Kbound}

We now establish the upper bound on $\overline K$
in Eq.~\eqref{eq:targets}.
The opposite signs of the Abelian Berry curvatures
of the valence and conduction subspaces allow us
to simplify the sum of the two contributions
entering $\overline K$.

In the orthonormal tangent directions introduced
in Appendix~\ref{app:conventions}, Eq.~\eqref{eq:K}
takes the form
\begin{align}
    \widehat K_v^\dagger
    &=\sum_{\mathrm{cyc}}
    \widehat\Omega_{jk}\Xh_i
    -\sum_{\mathrm{cyc}}\Xh_i\widehat F^v_{jk},
    \nonumber\\
    \widehat K_c
    &=-\sum_{\mathrm{cyc}}
    \widehat\Omega_{jk}\Xh_i
    -\sum_{\mathrm{cyc}}\widehat F^c_{jk}\Xh_i,
    \label{eq:normalized_K}
\end{align}
where the cyclic sum runs over
$(i,j,k)=(x,y,z),(y,z,x),(z,x,y)$.

Using the interband representation of the Berry
curvatures in Eq.~\eqref{eq:curv} and regrouping
the six terms in the cyclic sum, we obtain
\begin{equation}
\begin{aligned}
    \ii\sum_{\mathrm{cyc}}
    \Xh_i\widehat F^v_{jk}
    &=\sum_{\mathrm{cyc}}
    \Xh_i
    (\Xh_j^\dagger\Xh_k-\Xh_k^\dagger\Xh_j)\\
    &=\sum_{\mathrm{cyc}}
    (\Xh_i\Xh_j^\dagger\Xh_k
    -\Xh_k\Xh_j^\dagger\Xh_i)\\
    &=\sum_{\mathrm{cyc}}
    (\Xh_j\Xh_k^\dagger-\Xh_k\Xh_j^\dagger)
    \Xh_i\\
    &=\ii\sum_{\mathrm{cyc}}
    \widehat F^c_{jk}\Xh_i.
\end{aligned}
\label{eq:curvature_equality}
\end{equation}
Thus, the contributions involving the Berry
curvature matrices are identical, whereas those
involving their traces have opposite signs.

Introducing
\begin{equation}
    K_\Omega
    =\sum_{\mathrm{cyc}}
    \widehat\Omega_{jk}\Xh_i,
    \qquad
    K_F
    =\sum_{\mathrm{cyc}}
    \Xh_i\widehat F^v_{jk},
    \label{eq:Kparts}
\end{equation}
we can write Eq.~\eqref{eq:normalized_K} as
\begin{equation}
    \widehat K_v^\dagger=K_\Omega-K_F,
    \qquad
    \widehat K_c=-K_\Omega-K_F.
    \label{eq:Ksign}
\end{equation}
The cross terms therefore cancel in the sum
defining $\overline K$.
Since each term in Eq.~\eqref{eq:K} is trilinear
in the three interband matrices $X_x$, $X_y$, and
$X_z$, the normalization in Eq.~\eqref{eq:unit}
gives $K_v=\sqrt{\det g}\,\widehat K_v$ and
$K_c=\sqrt{\det g}\,\widehat K_c$, where
$\sqrt{\det g}=\sqrt{\lambda_x\lambda_y\lambda_z}$.
Using Eq.~\eqref{eq:JK}, we obtain
\begin{equation}
\begin{aligned}
    \frac{\overline K^2}{\det g}
    &=\frac12\left[
    \Tr(\widehat K_v^\dagger\widehat K_v)
    +\Tr(\widehat K_c^\dagger\widehat K_c)
    \right]\\
    &=\frac12\Tr\left[
    (K_\Omega-K_F)^\dagger(K_\Omega-K_F)
    +(K_\Omega+K_F)^\dagger(K_\Omega+K_F)
    \right]\\
    &=\Tr(K_\Omega^\dagger K_\Omega)
    +\Tr(K_F^\dagger K_F).
\end{aligned}
\label{eq:Kavg}
\end{equation}

The first term follows directly from the
orthonormality condition
$\Rea\Tr(\Xh_i^\dagger\Xh_j)=\delta_{ij}$,
\begin{equation}
\begin{aligned}
    \Tr(K_\Omega^\dagger K_\Omega)
    &=\widehat\Omega_{yz}^2
    +\widehat\Omega_{zx}^2
    +\widehat\Omega_{xy}^2\\
    &=4\mu^2.
\end{aligned}
\label{eq:KOmega}
\end{equation}

\emph{Bound in terms of the quantum geometric tensor.}---
To estimate the second term in Eq.~\eqref{eq:Kavg},
we use the rearrangement in
Eq.~\eqref{eq:curvature_equality},
\begin{equation}
    \ii K_F
    =\sum_{\mathrm{cyc}}
    (\Xh_i\Xh_j^\dagger\Xh_k
    -\Xh_k\Xh_j^\dagger\Xh_i).
    \label{eq:KF_expansion}
\end{equation}
Each term in this sum can be bounded by the
determinant of the quantum geometric tensor
restricted to the $ik$ plane.

Specifically, applying Proposition~3.1 of
Nobori~\cite{smAIIsNobori2025} to the interband
matrices and using Eq.~\eqref{eq:normalized_QGT},
we obtain
\begin{equation}
\begin{aligned}
    &\Tr\left[
    (\Xh_i\Xh_j^\dagger\Xh_k
    -\Xh_k\Xh_j^\dagger\Xh_i)^\dagger
    (\Xh_i\Xh_j^\dagger\Xh_k
    -\Xh_k\Xh_j^\dagger\Xh_i)
    \right]\\
    &\quad\leq
    \Tr(\Xh_j^\dagger\Xh_j)
    \left[
    \Tr(\Xh_i^\dagger\Xh_i)
    \Tr(\Xh_k^\dagger\Xh_k)
    -\left|\Tr(\Xh_i^\dagger\Xh_k)\right|^2
    \right]\\
    &\quad=
    \Gt_{jj}
    \begin{vmatrix}
        \Gt_{ii}&\Gt_{ik}\\
        \Gt_{ki}&\Gt_{kk}
    \end{vmatrix}\\
    &\quad=
    \begin{vmatrix}
        1&\ii\widehat\Omega_{ik}/2\\
        -\ii\widehat\Omega_{ik}/2&1
    \end{vmatrix}
    =1-\frac14\widehat\Omega_{ik}^2.
\end{aligned}
\label{eq:minor}
\end{equation}

Applying the Cauchy--Schwarz inequality to the
three terms in Eq.~\eqref{eq:KF_expansion} and
then using Eq.~\eqref{eq:minor}, we find
\begin{equation}
\begin{aligned}
    \Tr(K_F^\dagger K_F)
    &\leq3\sum_{\mathrm{cyc}}\Tr\left[
    (\Xh_i\Xh_j^\dagger\Xh_k
    -\Xh_k\Xh_j^\dagger\Xh_i)^\dagger
    (\Xh_i\Xh_j^\dagger\Xh_k
    -\Xh_k\Xh_j^\dagger\Xh_i)
    \right]\\
    &\leq3\sum_{\mathrm{cyc}}
    \left(1-\frac14\widehat\Omega_{ik}^2\right)\\
    &=9-\frac34\left(
    \widehat\Omega_{xy}^2
    +\widehat\Omega_{yz}^2
    +\widehat\Omega_{zx}^2
    \right)\\
    &=9-3\mu^2.
\end{aligned}
\label{eq:Kf}
\end{equation}

Combining Eqs.~\eqref{eq:Kavg},
\eqref{eq:KOmega}, and~\eqref{eq:Kf}, we obtain
\begin{equation}
\begin{aligned}
    \frac{\overline K^2}{\det g}
    &=\Tr(K_\Omega^\dagger K_\Omega)
    +\Tr(K_F^\dagger K_F)\\
    &\leq4\mu^2+9-3\mu^2
    =9+\mu^2.
\end{aligned}
\end{equation}
This establishes the desired upper bound
\begin{equation}
    \overline K
    \leq\sqrt{\det g}\sqrt{9+\mu^2}
    \leq\sqrt{\det g}
    \left(3+\frac{\mu^2}{6}\right).
    \label{eq:finalK}
\end{equation}

\subsection{Local bound on the averaged absolute densities}
\label{sec:degenerate}
We are now in a position to combine the bounds
on $\overline J$ and $\overline K$.
Substituting Eqs.~\eqref{eq:finalJ}
and~\eqref{eq:finalK} into Eq.~\eqref{eq:reduction}
gives
\begin{equation}
\begin{aligned}
    \frac12\mathbb E_a
    \left(|p_3^v|+|p_3^c|\right)
    &\leq
    \frac5{4\pi^2}\overline J
    +\frac1{8\sqrt2\pi^2}\overline K\\
    &\leq
    \frac{\sqrt{\det g}}{8\sqrt2\pi^2}
    \left[
        5\left(1-\frac{\mu^2}{24}\right)
        +3+\frac{\mu^2}{6}
    \right]\\
    &=
    \frac{\sqrt{\det g}}{\sqrt2\pi^2}
    \left(1-\frac{\mu^2}{192}\right).
\end{aligned}
\label{eq:strengthened}
\end{equation}

When $\det g=0$, the three interband matrices
$X_x,X_y,X_z$ are linearly dependent over the
real numbers. The Gram determinants defining
$J_v$ and $J_c$ therefore vanish.
The matrices $K_v$ and $K_c$ also vanish since
they are alternating trilinear functions of
$X_x,X_y,X_z$ over the real numbers.

We thus obtain the local quantum geometric
bound throughout the Brillouin zone,
\begin{equation}
    \frac12\mathbb E_a
    \left(|p_3^v|+|p_3^c|\right)
    \leq
    \frac{\sqrt{\det g}}{\sqrt2\pi^2}.
    \label{eq:local}
\end{equation}
Equation~\eqref{eq:strengthened} further implies
that saturation at a momentum with $\det g>0$
requires the Abelian Berry curvature to vanish.

\section{Topological lower bound on the quantum volume}
\label{app:topology}

In this Appendix, we establish the integral relations
used in Appendix~\ref{app:reference} and combine them
with the local quantum geometric bound derived in
Appendix~\ref{app:geometry} to obtain the topological
lower bound on the quantum volume.
We further demonstrate that the bound can be saturated
by a four-band lattice Dirac Hamiltonian with
finite-range hopping.

\subsection{Vanishing of the Abelian Chern--Simons integral}

We first establish the identity
in Eq.~\eqref{eq:abelian_vanish_B}.
For the valence subspace, we introduce the Abelian
Berry connection $\alpha_i=\Tr A_i^v$ and the
corresponding Berry curvature vector
$\bm\Omega=(\Omega_{yz},\Omega_{zx},\Omega_{xy})$.
Since the trace of a commutator vanishes,
we have
\begin{equation}
    \bm\Omega(\bm k)
    =\nabla_{\bm k}\times\bm\alpha(\bm k).
    \label{eq:trace_curl}
\end{equation}
Time-reversal symmetry implies
$\bm\Omega(-\bm k)=-\bm\Omega(\bm k)$.
Consequently,
\begin{equation}
    \nabla_{\bm k}\times[\bm\alpha(-\bm k)]
    =-\bm\Omega(-\bm k)
    =\bm\Omega(\bm k).
    \label{eq:TR_connection_curl}
\end{equation}

Using this relation and integrating by parts over
the periodic Brillouin zone, we obtain
\begin{equation}
\begin{aligned}
    \int_{\BZ}\bm\alpha(\bm k)\cdot
    \bm\Omega(\bm k)\,\dd^3k
    &=
    \int_{\BZ}\bm\alpha(\bm k)\cdot
    \left[\nabla_{\bm k}\times
    \bm\alpha(-\bm k)\right]\dd^3k\\
    &=
    \int_{\BZ}\bm\alpha(-\bm k)\cdot
    \bm\Omega(\bm k)\,\dd^3k\\
    &=
    -\int_{\BZ}\bm\alpha(\bm k)\cdot
    \bm\Omega(\bm k)\,\dd^3k,
\end{aligned}
\label{eq:abelian_calculation}
\end{equation}
where the last equality follows from the change
of variables $\bm k\rightarrow-\bm k$ and the
oddness of the Abelian Berry curvature.
The integral therefore vanishes.
Applying the same argument to the conduction
subspace yields
\begin{equation}
    \int_{\BZ}\Tr A^v\wedge\Tr F^v
    =
    \int_{\BZ}\Tr A^c\wedge\Tr F^c
    =0.
    \label{eq:abelian_vanish}
\end{equation}
This identity holds in any smooth periodic Bloch
frame and requires no additional gauge constraint.

\subsection{Quantum volume bound from the strong \texorpdfstring{$\Ztwo$}{Z2} index}

Equation~\eqref{eq:abelian_vanish} ensures that
the reformulation of the Chern--Simons integral
in Appendix~\ref{app:reference} applies to both
the valence and conduction subspaces.

Let $\nu_0^v$ and $\nu_0^c$ denote the strong
$\Ztwo$ invariants of the valence and conduction
subspaces, respectively.
Their direct sum is the full four-band Hilbert
space, which is topologically trivial.
The additivity of the strong $\Ztwo$ invariant
under direct sums~\cite{smAIIsFreed2013}
therefore implies
\begin{equation}
    \nu_0^v+\nu_0^c\equiv0\pmod{2},
    \qquad
    \nu_0^v=\nu_0^c=\nu_0.
    \label{eq:complement_index}
\end{equation}

Using the relation between the Chern--Simons
invariant and the strong $\Ztwo$ invariant
reviewed in Appendix~\ref{app:conventions}
\cite{smAIIsWang2010,smAIIsGawedzki2016},
we obtain, for almost every fixed reference
state $\ket a$,
\begin{equation}
\begin{aligned}
    \int_{\BZ}p_3^v(\bm k;a)\,\dd^3k
    &\equiv\frac{\nu_0^v}{2}
    =\frac{\nu_0}{2}\pmod{1},\\
    \int_{\BZ}p_3^c(\bm k;a)\,\dd^3k
    &\equiv\frac{\nu_0^c}{2}
    =\frac{\nu_0}{2}\pmod{1}.
\end{aligned}
\label{eq:equivalence}
\end{equation}
Together with Eq.~\eqref{eq:strong_index},
this establishes Eq.~\eqref{eq:congruences}.

In the strong topological phase, both integrals
are quantized to half-integers, and their absolute
values are bounded from below by $1/2$.
For either value of $\nu_0$, we thus have
\begin{equation}
    \frac{\nu_0}{2}
    \leq\frac12\left[
    \left|\int_{\BZ}p_3^v(\bm k;a)\,\dd^3k\right|
    +
    \left|\int_{\BZ}p_3^c(\bm k;a)\,\dd^3k\right|
    \right].
    \label{eq:topological_lower_bound}
\end{equation}

Taking the uniform average over the reference
state $\ket a$ and applying the triangle
inequality, we find
\begin{equation}
\begin{aligned}
    \frac{\nu_0}{2}
    &\leq
    \frac12\mathbb E_a\left[
    \left|\int_{\BZ}p_3^v\,\dd^3k\right|
    +
    \left|\int_{\BZ}p_3^c\,\dd^3k\right|
    \right]\\
    &\leq
    \frac12\mathbb E_a
    \int_{\BZ}
    \left(|p_3^v|+|p_3^c|\right)\dd^3k\\
    &=
    \int_{\BZ}
    \frac12\mathbb E_a
    \left(|p_3^v|+|p_3^c|\right)\dd^3k\\
    &\leq
    \frac1{\sqrt2\pi^2}
    \int_{\BZ}\sqrt{\det g}\,\dd^3k\\
    &=\frac{\VQ}{\sqrt2\pi^2}.
\end{aligned}
\label{eq:combined_bound}
\end{equation}
The nonnegativity of the integrand allows us
to interchange the reference-state average and
the momentum integration.
The last inequality follows from the local
quantum geometric bound in Eq.~\eqref{eq:local}.

We thus arrive at the desired topological
lower bound on the quantum volume,
\begin{equation}
    \VQ\geq\frac{\pi^2}{\sqrt2}\,\nu_0.
    \label{eq:final_volume_bound}
\end{equation}

\subsection{Saturation in a four-band Dirac model}
\label{sec:saturation}

The bound in Eq.~\eqref{eq:final_volume_bound} is saturated
by the following four-band lattice Dirac Hamiltonian,
\begin{equation}
    H(\bm{k})=
    \sum_{i=x,y,z}d_i(\bm{k})\Gamma_i
    +d_4(\bm{k})\Gamma_4,
    \label{eq:saturating_model}
\end{equation}
where $\Gamma_i=\tau_x\otimes\sigma_i$,
$\Gamma_4=\tau_z\otimes I_2$, and
\begin{equation}
    \begin{aligned}
        d_i(\bm{k})
        &=\frac{1}{4}\sin k_i
        \prod_{j\neq i}(1+\cos k_j),\\
        d_4(\bm{k})
        &=\frac{1}{4}
        \prod_{i=x,y,z}(1+\cos k_i)-1.
    \end{aligned}
    \label{eq:saturating_coefficients}
\end{equation}
The momentum dependence follows from the Brillouin
discretizations of the first derivative and the
Laplacian in Ref.~\cite{smAIIsDurr2011}.

This Hamiltonian describes a gapped strong topological
insulator with $\nu_0=1$.
To demonstrate that the quantum volume bound is saturated,
we show that the normalized vector
$\hat{\bm d}=\bm d/|\bm d|$ covers the unit three-sphere
$S^3$ exactly once.

From Eq.~\eqref{eq:saturating_coefficients}, the $\Gamma$
point is mapped to the north pole of $S^3$, whereas
the entire boundary of the Brillouin zone is mapped
to the south pole.
We parametrize $S^3$ as
\begin{equation}
    \hat{\bm d}
    =(\sin\chi\,\bm n,\cos\chi),
    \qquad
    \bm n\in S^2,\quad 0\leq\chi\leq\pi.
    \label{eq:saturation_sphere}
\end{equation}
For each fixed $\bm n$, varying $\chi$ from $0$ to
$\pi$ traces a meridian connecting the two poles
through the equatorial point $(\bm n,0)$.

To identify the corresponding paths in the Brillouin
zone, we observe from Eq.~\eqref{eq:saturating_coefficients}
that
\begin{equation}
    \frac{d_i}{1+d_4}
    =\frac{\sin k_i}{1+\cos k_i}
    =\tan\frac{k_i}{2}.
    \label{eq:saturation_tangent}
\end{equation}
We therefore consider the paths
\begin{equation}
    k_i(r)=2\arctan(rn_i),
    \qquad 0\leq r<\infty.
    \label{eq:saturation_paths}
\end{equation}
Since the transformation $k_i\mapsto\tan(k_i/2)$
maps the interior of the Brillouin zone bijectively
onto $\mathbb R^3$, these paths cover the entire
interior as $\bm n$ varies over $S^2$.
Along each path, we have
\begin{equation}
    (d_x,d_y,d_z)=r(1+d_4)\bm n,
    \label{eq:saturation_direction}
\end{equation}
so that $\hat{\bm d}$ remains on the meridian
specified by $\bm n$.

It remains to show that each meridian is traversed
exactly once.
Using $1+\cos k_i=2/(1+r^2n_i^2)$, we obtain
\begin{equation}
\begin{aligned}
    \cot\chi
    &=\frac{d_4}{\sqrt{d_x^2+d_y^2+d_z^2}}\\
    &=\frac{d_4}{r(1+d_4)}\\
    &=\frac{2-\prod_i(1+r^2n_i^2)}{2r}\\
    &=\frac{1}{2r}-\frac{r}{2}
    -\frac{r^3}{2}\sum_{i<j}n_i^2n_j^2
    -\frac{r^5}{2}n_x^2n_y^2n_z^2.
\end{aligned}
\label{eq:saturation_monotonicity}
\end{equation}
For any fixed $\bm n$, the right-hand side decreases
strictly from $+\infty$ to $-\infty$ as $r$ increases
from zero to infinity.
Consequently, the polar angle $\chi$ increases
monotonically from $0$ to $\pi$, and each meridian
is traversed exactly once.

Since the quantum metric is given by
\begin{equation}
    g_{ij}
    =\frac{1}{2}
    \partial_i\hat{\bm d}\cdot\partial_j\hat{\bm d},
    \label{eq:saturation_metric}
\end{equation}
the single covering of $S^3$ yields
\begin{equation}
    \VQ
    =\frac{1}{2\sqrt{2}}\Vol(S^3)
    =\frac{\pi^2}{\sqrt{2}},
    \label{eq:saturation}
\end{equation}
which establishes the saturation of the bound.
This analytical result agrees with the numerical
result presented in Sec.~III of the main text.

\section{Extension of the quantum volume bound
to a class of axion insulators}
\label{app:axion}

The local quantum geometric bound in
Eq.~\eqref{eq:local} holds independently of
time-reversal symmetry.
In this Appendix, we establish sufficient conditions
under which the quantum volume bound derived in
Appendix~\ref{app:topology} extends to axion
insulators.

We consider three-dimensional four-band insulators
with two valence and two conduction bands.
Throughout this Appendix, we assume that the three
first Chern numbers of the valence subspace vanish,
\begin{equation}
    C_{xy}=C_{yz}=C_{zx}=0.
    \label{eq:axion_chern}
\end{equation}
The first Chern numbers of the complementary
conduction subspace then vanish as well.
Consequently, smooth and periodic Bloch frames
exist for both band subspaces.

We further assume that, in the chosen orbital
basis, the Bloch Hamiltonian satisfies
\begin{equation}
    G H(\bm k)G^{-1}=H(R\bm k),
    \qquad \det R=-1,
    \label{eq:axion_symmetry}
\end{equation}
where $G$ is a momentum-independent unitary or
antiunitary operator and $R\in O(3)$ describes
its action on momentum.
For a spatial point-group operation $O$,
the corresponding momentum transformation is
$R=O$ for a unitary symmetry and $R=-O$ for
an antiunitary symmetry obtained by combining
$O$ with time reversal.

Such symmetries include inversion, mirror reflection,
rotoinversion, and proper rotations combined with
time reversal.
They quantize the Chern--Simons axion angle
$\theta_{\mathrm{CS}}=2\pi P_3$ to $0$ or $\pi$
modulo $2\pi$
\cite{Turner2012,Varjas2015Glide,
VarnavaSouzaVanderbilt2020,AhnYang2019C2T}.

Under the above assumptions, we show that the
same symmetries ensure the vanishing of the
Abelian Chern--Simons integrals of both band
subspaces.
We then establish the relation between their
Chern--Simons invariants and derive the quantum
volume bound for the nontrivial axion phase
with $\theta_{\mathrm{CS}}=\pi$.

\subsection{Symmetry constraints on the Abelian
Chern--Simons integral}
\label{sec:axion_abelian}

We first consider the valence subspace and suppress
the superscript $v$.
Following Appendix~\ref{app:topology}, we write
the Abelian Berry connection and curvature as
\begin{equation}
    \bm\alpha=\Tr\bm A,
    \qquad
    \bm\Omega=\nabla_{\bm k}\times\bm\alpha,
    \label{eq:axion_abelian_connection}
\end{equation}
where $\bm\Omega=(\Omega_{yz},\Omega_{zx},\Omega_{xy})$.
The Abelian Chern--Simons integral is then given by
\begin{equation}
    I=\frac{1}{8\pi^2}
    \int_{\BZ}\Tr A\wedge\Tr F
    =\frac{1}{8\pi^2}
    \int_{\BZ}\bm\alpha\cdot\bm\Omega\,\dd^3k.
    \label{eq:axion_abelian_integral}
\end{equation}

We first establish that $I$ is invariant under
arbitrary smooth and periodic gauge transformations.
Let $\bm\alpha'$ denote the Abelian Berry connection
in another smooth and periodic Bloch frame.
Since the Abelian Berry curvature is gauge invariant,
we have
\begin{equation}
    \nabla_{\bm k}\times\bm\alpha'
    =\nabla_{\bm k}\times\bm\alpha
    =\bm\Omega.
    \label{eq:axion_curl}
\end{equation}
Integrating by parts over the periodic Brillouin
zone gives
\begin{equation}
\begin{aligned}
    8\pi^2 I'
    &=\int_{\BZ}
    \bm\alpha'\cdot
    (\nabla_{\bm k}\times\bm\alpha)\,\dd^3k\\
    &=\int_{\BZ}
    \bm\alpha\cdot
    (\nabla_{\bm k}\times\bm\alpha')\,\dd^3k\\
    &=8\pi^2 I.
\end{aligned}
\label{eq:axion_gauge_invariance}
\end{equation}
Thus, the Abelian Chern--Simons integral is strictly
gauge invariant.

We now use the symmetry in
Eq.~\eqref{eq:axion_symmetry} to construct another
smooth and periodic valence-band frame,
\begin{equation}
    \ket{v_n'(R\bm k)}=G\ket{v_n(\bm k)},
    \qquad n=1,2.
    \label{eq:axion_transformed_frame}
\end{equation}
Since $G$ is momentum independent, the definition
of the Berry connection and the chain rule give
\begin{equation}
    \bm\alpha'(R\bm k)
    =\pm R\bm\alpha(\bm k),
    \label{eq:axion_connection_transform}
\end{equation}
where the upper and lower signs correspond to
unitary and antiunitary symmetries, respectively.
Taking the curl with respect to $R\bm k$ yields
\begin{equation}
    \bm\Omega(R\bm k)
    =\pm\det(R)R\bm\Omega(\bm k).
    \label{eq:axion_curvature_transform}
\end{equation}

Substituting Eqs.~\eqref{eq:axion_connection_transform}
and~\eqref{eq:axion_curvature_transform} into
Eq.~\eqref{eq:axion_abelian_integral}, we obtain
\begin{equation}
\begin{aligned}
    8\pi^2 I'
    &=\int_{\BZ}
    \bm\alpha'(R\bm k)\cdot
    \bm\Omega(R\bm k)\,\dd^3k\\
    &=\det(R)\int_{\BZ}
    [R\bm\alpha(\bm k)]\cdot
    [R\bm\Omega(\bm k)]\,\dd^3k\\
    &=\det(R)\int_{\BZ}
    \bm\alpha(\bm k)\cdot
    \bm\Omega(\bm k)\,\dd^3k\\
    &=8\pi^2\det(R)I.
\end{aligned}
\label{eq:axion_integral_transform}
\end{equation}
Combining this result with
Eq.~\eqref{eq:axion_gauge_invariance} gives
$I=\det(R)I$.
Since $\det R=-1$, the integral vanishes.

The same argument applies to the conduction subspace.
Consequently,
\begin{equation}
    \int_{\BZ}\Tr A^v\wedge\Tr F^v
    =
    \int_{\BZ}\Tr A^c\wedge\Tr F^c
    =0.
    \label{eq:axion_abelian_vanish}
\end{equation}
This identity holds in any smooth and periodic
Bloch frame, even when the Abelian Berry curvature
is locally nonzero.

\subsection{Chern--Simons integrals of complementary
band subspaces}
\label{sec:axion_complement}

Let $P_3^v$ and $P_3^c$ denote the Chern--Simons
integrals of the valence and conduction bands,
respectively, with $P_3^v=P_3$ as defined in
Eq.~\eqref{eq:CS}.
For the two complementary band subspaces,
we establish the relation
\begin{equation}
    P_3^v+P_3^c\equiv0\pmod{1}.
    \label{eq:axion_complement}
\end{equation}
This relation requires only the existence of
smooth and periodic Bloch frames for both
subspaces and is independent of the symmetry
in Eq.~\eqref{eq:axion_symmetry}.

Combining the valence and conduction Bloch frames
into the unitary matrix $U=(U_v,U_c)$, we obtain
the Berry connection of the full four-band Hilbert
space,
\begin{equation}
    \mathcal A=-\ii U^\dagger\dd U
    =
    \begin{pmatrix}
        A^v & B\\
        B^\dagger & A^c
    \end{pmatrix},
    \qquad
    B=-\ii U_v^\dagger\dd U_c,
    \label{eq:axion_full_connection}
\end{equation}
where $B$ is the interband Berry connection.
Since $U$ is unitary, the curvature of the full
Berry connection vanishes,
\begin{equation}
    \dd\mathcal A+\ii\mathcal A\wedge\mathcal A=0.
    \label{eq:axion_full_curvature}
\end{equation}
The two diagonal blocks of
Eq.~\eqref{eq:axion_full_curvature} give
\begin{align}
    F^v
    &=\dd A^v+\ii A^v\wedge A^v
    =-\ii B\wedge B^\dagger,
    \nonumber\\
    F^c
    &=\dd A^c+\ii A^c\wedge A^c
    =-\ii B^\dagger\wedge B.
    \label{eq:axion_interband_curvature}
\end{align}

For brevity, we suppress the wedge products in the
following calculation.
For fixed smooth and periodic Bloch frames, adding
the Chern--Simons integrals of the two subspaces
and using Eq.~\eqref{eq:axion_interband_curvature}
yields
\begin{equation}
\begin{aligned}
    8\pi^2(P_3^v+P_3^c)
    &=
    \int_{\BZ}\Tr\left[
        A^vF^v+A^cF^c
        -\frac{\ii}{3}
        \left((A^v)^3+(A^c)^3\right)
    \right]\\
    &=
    -\frac{\ii}{3}
    \int_{\BZ}\Tr\left[
        (A^v)^3+(A^c)^3
        +3A^vBB^\dagger
        +3A^cB^\dagger B
    \right].
\end{aligned}
\label{eq:axion_CS_sum}
\end{equation}

The integrand can be expressed in terms of the
full Berry connection.
Using the block structure in
Eq.~\eqref{eq:axion_full_connection} and the
cyclicity of the trace, we find
\begin{equation}
\begin{aligned}
    \Tr\mathcal A^3
    &=
    \Tr\left[
    \begin{pmatrix}
        A^v&B\\
        B^\dagger&A^c
    \end{pmatrix}^{\!3}
    \right]\\
    &=
    \Tr\left[
        (A^v)^3+(A^c)^3
        +3A^vBB^\dagger
        +3A^cB^\dagger B
    \right].
\end{aligned}
\label{eq:axion_full_cube}
\end{equation}

Combining Eqs.~\eqref{eq:axion_CS_sum}
and~\eqref{eq:axion_full_cube}, we obtain
\begin{equation}
\begin{aligned}
    P_3^v+P_3^c
    &=-\frac{\ii}{24\pi^2}
    \int_{\BZ}\Tr\mathcal A^3\\
    &=\frac{1}{24\pi^2}
    \int_{\BZ}\Tr(U^\dagger\dd U)^3
    \in\mathbb Z.
\end{aligned}
\label{eq:axion_winding}
\end{equation}
The last integral is the three-dimensional winding
number of the unitary matrix $U(\bm k)$
\cite{Ryu2010}, which establishes
Eq.~\eqref{eq:axion_complement}.

We now consider the nontrivial axion phase with
$\theta_{\mathrm{CS}}=\pi$.
Equation~\eqref{eq:axion_complement} implies
\begin{equation}
    P_3^c\equiv P_3^v
    \equiv\frac12\pmod{1}.
    \label{eq:axion_half_quantization}
\end{equation}
Together with the vanishing of the Abelian
Chern--Simons integrals in
Eq.~\eqref{eq:axion_abelian_vanish}, the
reformulation in Appendix~\ref{app:reference}
gives
\begin{equation}
    \int_{\BZ}p_3^v(\bm k;a)\,\dd^3k
    \equiv
    \int_{\BZ}p_3^c(\bm k;a)\,\dd^3k
    \equiv\frac12\pmod{1}
    \label{eq:axion_congruences}
\end{equation}
for almost every reference state $\ket a$.

Averaging over the reference states and applying
the local quantum geometric bound in
Eq.~\eqref{eq:local}, we obtain
\begin{equation}
\begin{aligned}
    \frac12
    &\leq
    \frac12\mathbb E_a\left[
        \left|\int_{\BZ}p_3^v\,\dd^3k\right|
        +\left|\int_{\BZ}p_3^c\,\dd^3k\right|
    \right]\\
    &\leq
    \int_{\BZ}
    \frac12\mathbb E_a
    \left(|p_3^v|+|p_3^c|\right)\dd^3k\\
    &\leq
    \frac{1}{\sqrt2\pi^2}
    \int_{\BZ}\sqrt{\det g}\,\dd^3k
    =\frac{\VQ}{\sqrt2\pi^2}.
\end{aligned}
\label{eq:axion_combined_bound}
\end{equation}

We thus conclude that, for three-dimensional
four-band insulators with two valence and two
conduction bands satisfying
Eqs.~\eqref{eq:axion_chern} and
\eqref{eq:axion_symmetry}, a quantized axion
angle $\theta_{\mathrm{CS}}=\pi$ enforces
the quantum volume bound
\begin{equation}
    \VQ\geq\frac{\pi^2}{\sqrt2}.
    \label{eq:axion_volume_bound}
\end{equation}